\documentclass[sigconf]{acmart}
\usepackage[utf8]{inputenc}
\AtBeginDocument{%
  }

\copyrightyear{2027}
\acmYear{2027}
\setcopyright{cc}
\setcctype{by}
\acmConference[CHI '27]{Proceedings of the 2027 CHI Conference on Human Factors in Computing Systems}{May 10--14, 2027}{Pittsburgh, PA, USA}
\acmBooktitle{Proceedings of the 2027 CHI Conference on Human Factors in Computing Systems (CHI '27), May 10--14, 2027, Pittsburgh, PA, USA}
\acmDOI{10.1145/3856830.3875918}
\acmISBN{979-8-4007-3071-9/2027/05}

\begin{document}

\title{From Reaction to Participation: Designing Embodied Social Participation in Human-Humanoid Co-viewing}
\author{DaeHo Lee}
\authornote{Both authors contributed equally to this research.}
\orcid{0009-0007-9149-5676}
\affiliation{
  \institution{Department of AI, Gwangju Institute of Science and Technology}
  \city{Gwangju}
  \country{Republic of Korea}
}
\email{leedaeho@gm.gist.ac.kr}

\author{Jongyun Woo}
\authornotemark[1]
\orcid{0009-0007-6888-3259}
\affiliation{
  \institution{Department of AI, Gwangju Institute of Science and Technology}
  \city{Gwangju}
  \country{Republic of Korea}
}
\email{dnwhddbs45@gm.gist.ac.kr}

\author{ChungHa Lee}
\orcid{0000-0002-2041-6957}
\affiliation{
  \institution{Department of AI, Gwangju Institute of Science and Technology}
  \city{Gwangju}
  \country{Republic of Korea}
}
\email{chunghalee@gm.gist.ac.kr}

\author{Mugeon Song}
\orcid{0009-0007-4150-5864}
\affiliation{
  \institution{Department of AI, Gwangju Institute of Science and Technology}
  \city{Gwangju}
  \country{Republic of Korea}
}
\email{songmugeon@gm.gist.ac.kr}

\author{Pulkit Agrawal}
\orcid{0000-0001-8463-9917}
\affiliation{
  \institution{EECS, Massachusetts Institute of Technology}
  \city{Cambridge, Massachusetts}
  \country{USA}
}
\email{pulkitag@mit.edu}

\author{Jin-Hyuk Hong}
\authornote{Corresponding Author}
\orcid{0000-0002-8838-5667}
\affiliation{%
  \institution{Department of AI, Gwangju Institute of Science and Technology}
  \city{Gwangju}
  \country{Republic of Korea}
  }
\email{jh7.hong@gist.ac.kr}

\begin{teaserfigure}
  \includegraphics[width=\textwidth]{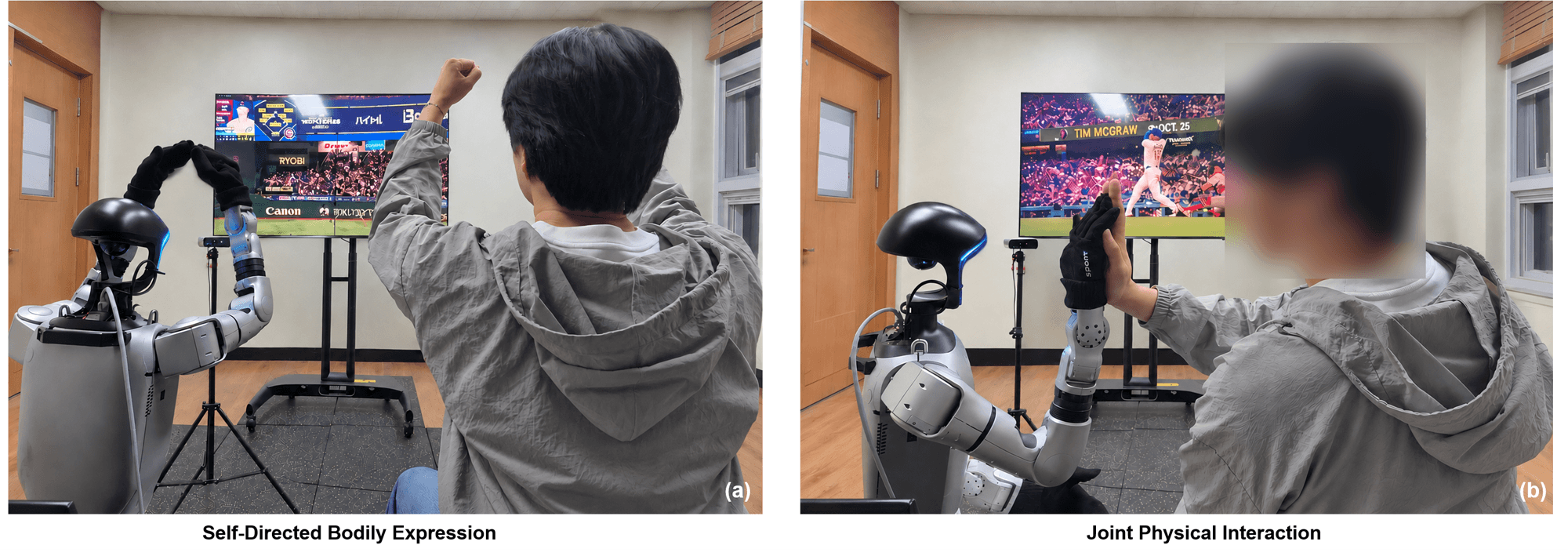}
  \caption{A humanoid co-viewing agent watching a baseball game with a participant. (a) The robot expresses its own reaction to the game through bodily movement; (b) the robot and viewer jointly enact a physical interaction. These illustrate two of the four conditions of bodily participation compared in our study. Baseball broadcast images © World Baseball Classic, Inc.}
  \Description{Two photographs of a participant seated beside a humanoid robot while watching a baseball game on a television. In the left image, the robot performs a self-directed bodily expression by raising its arms while the participant also reacts to the game. In the right image, the robot and participant engage in a joint physical interaction by completing a high-five.}
  \label{fig:teaser}
\end{teaserfigure}

\begin{abstract}
Co-viewing is a social experience in which people share reactions while attending to shared content, yet little is known about how physically embodied agents should participate. We developed a humanoid sports co-viewing agent using speech, bodily expression, and physical interaction. Following a five-participant pilot study, we conducted a within-subjects study with 20 participants comparing four different reaction configurations: voice-only, self-directed bodily expression, viewer-directed physical interaction, and joint physical interaction. The results revealed that bodily reactions increased perceived co-experience and robot excitement, while viewer-directed and joint physical interaction increased social presence, response pressure, and robot-directed gaze, with no significant differences in immersion across conditions. Interviews showed that a stronger sense of watching together could coexist with discomfort with robot-initiated touch or uncertainty about how to respond. From these findings, we argue that embodied co-viewers should support participation that viewers can understand, accept, or decline without unnecessarily disrupting engagement with shared content.
\end{abstract}

\ccsdesc[500]{Human-centered computing~Empirical studies in HCI}
\ccsdesc[500]{Human-centered computing~Interaction paradigms}

\keywords{Co-Viewing; Human-Robot Interaction; Embodiment}
\maketitle


\section{Introduction}
Co-viewing turns media consumption into a social experience: viewers share reactions, amplify each other's emotions, and feel present together~\cite{ducheneaut2008social, cesar2008social, weimann2020social, cummins2017mediated}. Prior research has shown how conversational agents, affective displays, and expressive gestures can support this experience in screen-based and virtual settings~\cite{zhang2026emotiv, kim2025bleacherbot, nam2024watch, andrews2024aicommentator}. A physically co-present humanoid can extend this social participation into the viewer's physical space. In addition to expressing reactions through speech, posture, and gesture, it can directly touch the viewer or invite joint physical interaction. Prior HRI research has shown that gesture and physical interaction can influence intimacy, trust, and affective responses between humans and robots~\cite{zheng2020can, law2021touching, gao2024human, wainer2006role}. Some work has even examined robot-initiated touch during media viewing, for example as a comforting intervention intended to regulate a viewer's emotional state~\cite{willemse2019social}. These studies establish that physical contact can matter, but leave open how it should be structured as part of a shared viewing experience.

In many dyadic interactions, such as conversation, greetings, or social touch, interaction requires sustained attention to and coordination with the partner~\cite{clark1991grounding}. On the other hand, co-viewing allows people to share an experience without continuously interacting with one another. The content can remain the primary focus, while social exchanges emerge intermittently as a secondary activity. This resembles Goffman's notion of an \textit{open state of talk}, in which people may initiate brief exchanges and return to silence without formally opening or closing an encounter~\cite{goffman1979footing}. A physically co-present robot can initiate touch or invite a joint gesture while the viewer remains engaged with the content.

To understand how these reactions involve the viewer, we draw on Goffman's participation framework, which considers how people are positioned relative to an interaction~\cite{goffman1979footing, goodwin1999participation}. Prior HRI research has used this perspective to examine how robots signal conversational roles, such as addressee, bystander, and overhearer~\cite{mutlu2009footing}. Here, we examine participation in robot-initiated reactions embedded within ongoing viewing, where interaction with the robot is not necessary for viewing to continue. We distinguish reactions by whether they are directed toward the viewer and whether their completion depends on the viewer's complementary bodily action. These properties provide a basis for describing the viewer as an observer of the robot's expression, a recipient of robot-initiated contact, or a joint participant in completing a gesture. Our focus is how these reaction configurations shape the experience of sharing a moment and the demands of participating alongside engagement with the content.

To investigate this challenge, we developed a humanoid sports co-viewing agent and compared a voice-only baseline with three embodied configurations that differed in how the robot socially participated in game reactions: expressing its own reaction through bodily movement, directing physical interaction toward the viewer, and inviting the viewer into a joint physical reaction. These conditions instantiate distinct configurations of embodied social participation, varying in how the robot involves the viewer in its reactions and how that participation is perceived.

Our findings distinguish between expressing reactions alongside the viewer and physically involving the viewer in them. Adding bodily reactions increased the sense of co-experience, perceived robot excitement, and enjoyment. Viewer-directed physical interaction and joint physical interaction strengthened social presence and response pressure, and also led viewers to orient visually toward the robot more often. However, greater robot-directed gaze did not simply correspond to greater distraction. The viewer-directed physical interaction condition received the highest distraction ratings, whereas joint physical interaction elicited descriptively more robot-directed gaze and was most frequently preferred. Together, these findings suggest that adding physical participation does not necessarily lead to a uniformly better co-viewing experience.

Our work makes three contributions:

(1) A humanoid co-viewing system that supports distinct forms of embodied social participation through self-directed bodily expression, viewer-directed physical interaction, and joint physical interaction.

(2) Empirical evidence showing that bodily reactions enhanced shared experience and enjoyment, while viewer-involving interactions further strengthened social presence and joint physical interaction was most frequently preferred, despite no significant additional gains in enjoyment or immersion in co-viewing.

(3) Design considerations derived from event-level observations for configuring embodied participation around viewer roles, relational appropriateness, legibility, negotiability, and continuity with shared content.
\section{Related Work}
\subsection{Agents in Social Co-Viewing}
Social co-viewing is a media experience in which people share not only the viewed content but also their reactions and interactions with others~\cite{harboe2008ambient, hocking1982sports}. Traditionally, such experiences have often involved people watching media together at the same time and place. Early work on social TV examined how viewers naturally interact while watching television together, showing that their social exchanges are closely coordinated with the ongoing structure of the media~\cite{ducheneaut2008social}. As communication and media technologies developed, researchers increasingly explored ways to support shared viewing experiences across spatial and temporal boundaries~\cite{qian2025co, kim2025bring, lee2024sportify}.

Early approaches to distributed co-viewing largely relied on screen-mediated representations of other viewers. Danmaku systems~\cite{wu2019danmaku, chen2017watching}, for example, overlay temporally synchronized comments from other viewers onto online videos, creating a sense of co-presence and liveness. Zhang et al. represented viewers' detected facial expressions as emoticons during online co-watching, improving togetherness and enjoyment~\cite{zhang2026emotiv}. Others have supported interaction through second-screen interfaces and text-based communication~\cite{feltwell2019designing, nee2020co, lee2026leaguebot, wang2025companioncast}. More recently, conversational AI agents have been introduced as co-viewing partners themselves. BleacherBot~\cite{kim2025bleacherbot} showed that matching an agent's interaction style to a viewer's preferred arousal level affected engagement and enjoyment during sports viewing. Collectively, these studies suggest that even lightweight representations of others’ reactions can shape feelings of togetherness, engagement, and enjoyment during co-viewing.

More recent work has moved beyond textual and screen-based cues toward embodied representations of co-viewers. Yakura et al. replayed previously recorded audience movements through virtual avatars in a VR concert, showing that embodied traces of other viewers could enhance the participation experience~\cite{yakura2020enhancing}. Watch Buddy~\cite{nam2024watch} similarly investigated an expressive virtual agent that used facial expressions, gestures, and voice during video consumption. A smaller body of work has further explored physically embodied robots as co-viewing companions, exploring conversational and embodied forms of co-viewing~\cite{wu2021tv, hagio2022tv}. However, these systems have limitedly treated the robot as a conversational or expressive co-viewer, leaving its capacity to physically involve the viewer in shared reactions comparatively underexplored.

\subsection{Physical Embodiment and Social Participation in HRI}

The physical embodiment of robots enables direct bodily interactions beyond the visual and auditory cues typically provided by screen-based or virtual co-viewers. Beyond verbal communication, HRI research has explored gestures and physical contact as means of communicating intentions and emotions~\cite{fischer2013impact,gamboa2025evaluating,chen2011touched,mutlu2009nonverbal}. Expressive bodily behaviors can also shape users' perceptions and collaborative experiences~\cite{gao2024human,tsiourti2019multimodal,yu2026tool}. However, comparative studies have found mixed social benefits of physical presence. A meta-analysis found no overall differences in social presence, anthropomorphism, or engagement between physical robots and non-physical representations~\cite{esterwood2025virtually}, whereas Konrad et al. found higher social presence for physical robots but limited differences in other perceptions~\cite{konrad2025robots}. These findings suggest that, rather than simply assuming that social interaction is enhanced by a robot’s mere physical presence, we need to examine how robots utilize their physical capabilities.

Among these embodied behaviors, physical touch has received particular attention because contact can carry social and relational meanings beyond verbal or visual expression. Prior studies examined how observing robot-initiated touch affects trust~\cite{law2021touching}, how contact direction shapes physiological and subjective responses~\cite{zhou2021tactile}, and how touch configurations interact with gaze cues to influence impressions~\cite{hirano2018communication}. Other studies have investigated how pre-touch cues affect perceived transparency and safety~\cite{zhao2026ready}, and how contact parameters such as force, speed, and location shape comfort and trust~\cite{hu2026toward}. Physical touch can also augment virtual agents: Hoppe et al. found that physically delivered touch increased a virtual agent's perceived human-likeness and co-presence~\cite{hoppe2020human}. In shared-media contexts, Willemse et al. examined robot-initiated touch during frightening video viewing~\cite{willemse2019social}.

However, prior HRI work has primarily focused on bodily interaction that occur in situations where interaction with the robot itself is the primary activity; for example, how a robot's gaze shapes the roles of participants in a conversation~\cite{mutlu2009footing}. Co-viewing differs because viewers primarily attend to shared content while engaging in intermittent social exchanges. In this setting, a physically co-present humanoid can not only express its own reactions but also directly involve viewers through touch or reciprocal gestures. Such involvement may strengthen the experience of watching together while introducing additional demands on viewers' attention and participation. It therefore remains unclear how these forms of bodily interaction shape co-viewing and position viewers within shared reactions. We explore these issues through the following research questions:

\begin{itemize}
    \item \textbf{RQ1.} \textit{How do different humanoid reaction configurations shape viewers' perceptions of the robot's reactions and their co-viewing experience?}
    \item \textbf{RQ2.} \textit{How do viewers interpret their involvement in the humanoid's reactions, and what opportunities and expectations for participation do they perceive?}
\end{itemize}
\section{Method}

\begin{figure*}[t]
\centering
\includegraphics[width=\textwidth]{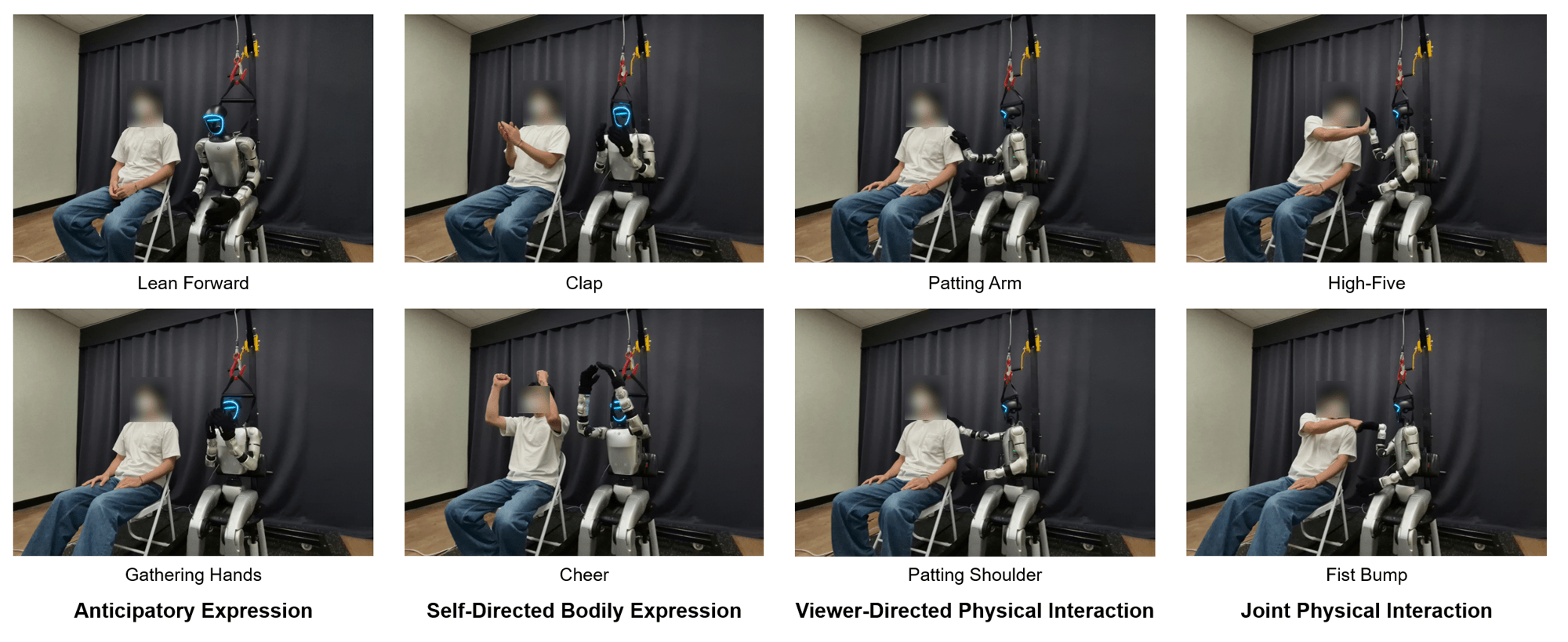}
\caption{Representative bodily behaviors used in our humanoid co-viewing system. We designed anticipatory expressions for moments in which the game outcome remained uncertain. After the outcome, bodily reactions were organized into three forms of social participation, including self-directed bodily expression, viewer-directed physical interaction, and joint physical interaction.}
\Description[Examples of humanoid co-viewing behaviors]{Eight photographs arranged in two rows and four columns show a humanoid seated beside a viewer. From left to right, the columns illustrate anticipatory bodily expression through leaning forward and bringing the hands together; self-directed bodily expression through clapping and cheering; viewer-directed physical interaction through arm and shoulder pats; and joint physical interaction through high-five and fist bump.}
\label{fig:behaviors}
\end{figure*}

In this work, we frame the humanoid as a \textit{social co-viewer} that watches sports with the user and shares its reactions, not merely as a system that reacts to game events. We designed the humanoid's co-viewing behaviors to represent different forms of social participation, ranging from expressing the robot's own reactions to directly involving the viewer in them. We did not isolate individual behavioral factors. Instead, we designed each condition as a socially meaningful configuration of behaviors representing a different form of participation. These configurations formed four study conditions, including voice-only (C1), self-directed bodily expression (C2), viewer-directed physical interaction (C3), and joint physical interaction (C4). The same humanoid was physically present in all conditions, allowing us to compare its configurations while keeping its physical presence constant. C1 served as a voice-only baseline without event-contingent bodily reactions or physical interaction. Our focus was on how a humanoid's bodily reactions and interactions shaped viewers' co-viewing experiences and involvement in co-viewing. Across conditions, the robot executed predefined reactions at annotated points synchronized with video playback.

\subsection{Humanoid Behavior Design} 
Behavior selection was informed by prior work on sports viewing behavior and social touch in HRI. We selected behaviors based on two considerations: their plausibility as reactions to positive sports events and the forms of viewer involvement they afforded. Specifically, we selected reactions the robot could complete independently (C2), direct toward the viewer without requiring a response (C3), or complete jointly with the viewer (C4).

For \textit{self-directed bodily expression}, we used clapping and cheering, which have been observed as forms of spectator response during sports events~\cite{proksch2023recurrence}. Fairley and Tyler observed baseball fans applauding and cheering after their team hit a home run during a live screening at a cinema~\cite{fairley2012bringing}. These behaviors allowed the robot to express its own excitement without directly involving the viewer or requiring a physical response. For \textit{viewer-directed physical interaction}, we used light pats on the viewer's arm and shoulder. Prior HRI work examined how people perceived a robot's pats on the forearm and shoulder~\cite{zamani2020effects}. When initiating these interactions, the robot turned its upper body toward the viewer,  positioning the viewer as the recipient of the physical reaction without requiring an active physical response. Finally, for \textit{joint physical interaction}, we selected high-five and fist bump, both of which have been described as forms of positive tactile communication in team sports~\cite{milius2020coaches}. The robot oriented toward the viewer in both viewer-directed and joint physical interaction. However, joint interactions required a response from the viewer to be completed. Because joint physical interaction requires the viewer to recognize the intended reciprocal action, we accompanied each initiating gesture with a brief verbal invitation ("High-five!" or "Fist bump!"). Prior work on robot-initiated physical interaction has highlighted the importance of explicit pre-contact cues for communicating a robot's intended action~\cite{zhao2026ready}. In addition to these outcome-contingent reactions, moments of anticipation and tension can arise while the outcome remains uncertain~\cite{thonhauser2019emotional, lehne2015toward}. To reflect this, we additionally designed an \textit{anticipatory expression} in which the robot leans forward and brings its hands together. 
We kept this anticipatory expression consistent across C2-C4, allowing the embodied conditions to differ primarily in how the robot socially responded after the outcome became clear. Figure~\ref{fig:behaviors} presents 8 representative bodily behaviors used in our system, while Table~\ref{tab:condition_comparison} summarizes the behavioral differences between adjacent conditions, including action type, physical contact, invitations, waiting, and response requirements. To support comparability between different configurations, we balanced reaction types within each embodied condition and matched target events and reaction onsets across condition-specific annotations of each clip (Sec.~\ref{sec:reaction-ann}). We compared the complete behavioral configurations rather than isolated interaction factors.

\begin{table*}[t]
\centering
\caption{Behavioral configurations across the four co-viewing conditions. The conditions differed in multiple behavioral properties rather than isolated interaction factors.}
\label{tab:condition_comparison}
\Description{Comparison of the four co-viewing conditions in terms of video-related speech, anticipatory bodily expression, outcome-related bodily actions, viewer-directed behavior, physical contact, response requirements, and idle motion.}

\resizebox{\textwidth}{!}{
\begin{tabular}{lcccc}
\toprule
\textbf{Behavioral Property} &
\textbf{C1: Voice-only} &
\textbf{C2: Self-directed} &
\textbf{C3: Viewer-directed} &
\textbf{C4: Joint physical} \\
\midrule

Video-related speech
& Video reactions
& Video reactions
& Video reactions
& Video reactions + explicit invitations \\

Anticipatory bodily expression
& None
& Leaning forward, gathering hands
& Leaning forward, gathering hands
& Leaning forward, gathering hands \\

Outcome-related bodily action
& None
& Clapping, cheering
& Arm and shoulder pats
& High-fives, fist bumps \\

Action directed toward viewer
& No
& No
& Yes
& Yes \\

Physical contact
& None
& None
& Robot-initiated
& Robot-initiated invitation for reciprocal contact \\

Viewer response required
& No
& No
& No
& Yes \\

Waiting for reciprocal response
& No
& No
& No
& Yes \\

\bottomrule
\end{tabular}
}
\end{table*}

\subsection{Implementation}
\begin{figure*}[t]
\centering
\includegraphics[width=\textwidth]{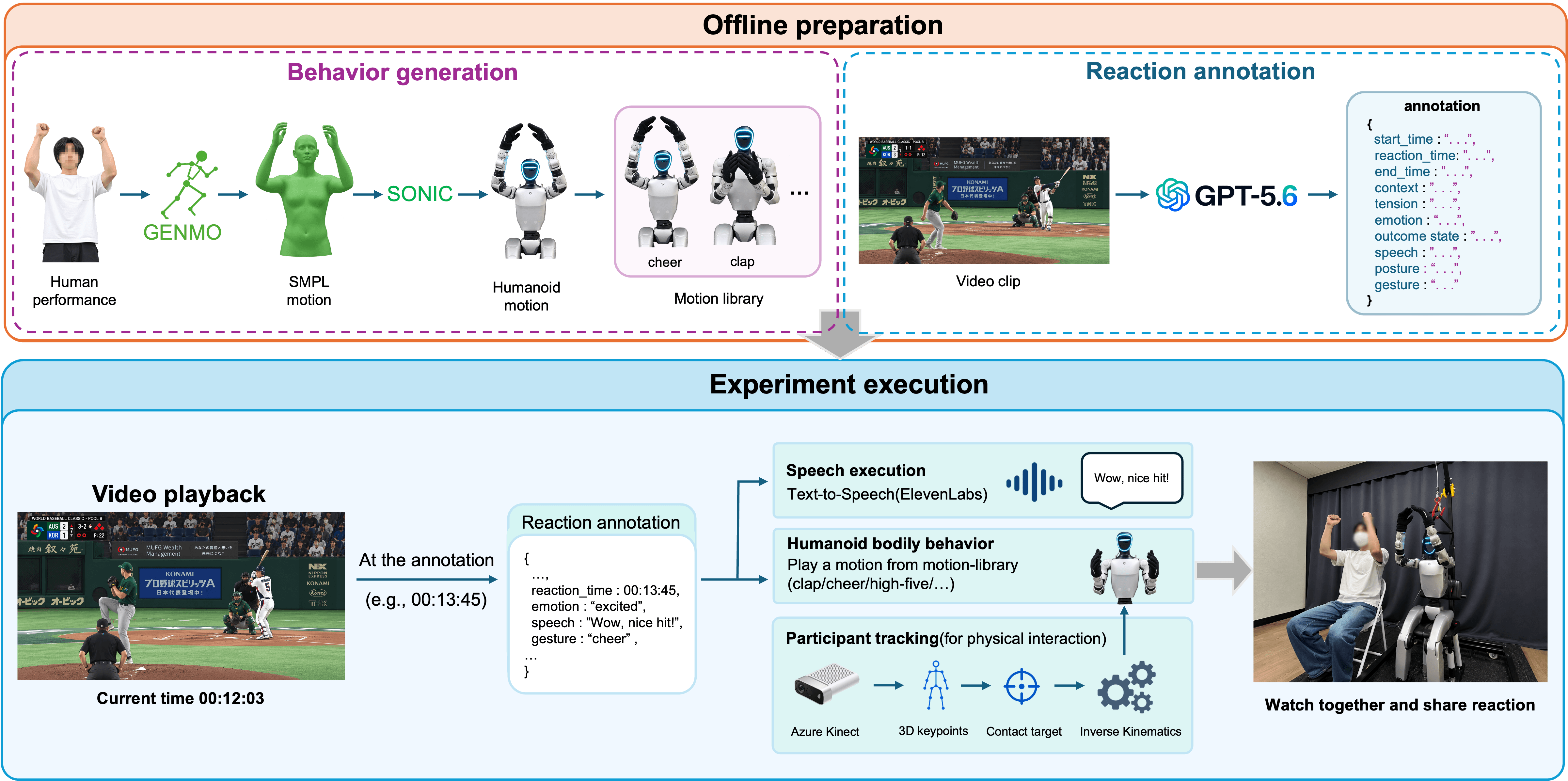}
\caption{Pipeline of our system. In the behavior generation stage, human-performed reactions are mapped to the humanoid to build a motion library, and sports video clips are annotated with event-level reaction timing, speech, and bodily behavior. During experiment execution, the predefined annotations are synchronized with video playback to trigger the corresponding verbal and bodily reactions. Physical interactions are further adapted online based on the participant's tracked body position. Baseball broadcast images © World Baseball Classic, Inc.}
\Description[A pipeline diagram]{The figure presents a two-stage system pipeline. The top stage shows behavior generation, including motion generation from human performances and event-level annotation of sports video clips. The bottom stage shows experiment execution, where video playback is synchronized with the annotations to trigger speech and humanoid bodily behaviors. Participant tracking is additionally used to adapt physical interactions through inverse kinematics.}
\label{fig:pipeline}
\end{figure*}

Figure~\ref{fig:pipeline} provides an overview of the pipeline used to generate and execute these reactions.
\subsubsection{Apparatus}
The co-viewing behaviors designed above were implemented on the Unitree G1\footnote{Unitree G1: \url{https://www.unitree.com/g1/}}. To realize these bodily behaviors in a seated co-viewing setting, we controlled 18 DoF in total, consisting of 14 DoF in the two arms, 2 DoF at the waist (yaw and pitch), and 2 DoF at the hip pitch joints (1 DoF per side). An Azure Kinect camera was used to track the participant's body position, enabling directed physical interactions to adapt to the participant's current position. The participant and the robot were seated side by side facing a TV screen on which the sports clips were presented.

\subsubsection{Humanoid Bodily Behavior Generation}
To generate the humanoid's bodily behaviors, we had a human perform the corresponding behaviors. The human motions were estimated from human performances using GENMO~\cite{li2025genmo} and mapped to the G1 using SONIC~\cite{sonic}. The resulting motions were adjusted to better fit the seated co-viewing setting. Physical interactions were adapted to each participant by adjusting the target contact position based on their current position and posture. We estimated 3D body keypoints using an Azure Kinect and transformed them into the robot coordinate system. The tracked body positions were used both to adapt viewer-directed interactions to the participant’s arm or shoulder using inverse kinematics and to detect responses to high-five and fist-bump invitations based on hand proximity. During periods without event-triggered reactions, the robot performed subtle idle motions to avoid appearing static between reactions, motivated by prior work showing that idle motion can make a robot appear more human-like and alive than remaining motionless~\cite{cuijpers2015motions}. We used three idle motion patterns, each approximately 4.5 seconds long and consisting of small upper-body and arm movements. Repetition of the same pattern was avoided, and the same idle mechanism was used across all experimental conditions. 

\subsubsection{Reaction Annotation}
 \label{sec:reaction-ann}
Each input clip, approximately 20–30 seconds in duration, was pre-segmented by the researchers to contain a single primary baseball episode. To align the robot's reactions with the flow of each clip, we used GPT-5.6 Sol\footnote{OpenAI GPT-5.6 Sol: \url{https://developers.openai.com/api/docs/models/gpt-5.6-sol}} with web access enabled to analyze both the visual and audio content and generate event-level reaction annotations. The model adopted the perspective of a supporter of the designated team and specified reaction timing, local game context, tension, emotion, verbal content, and gesture.

The generated annotations were initially used to construct C2 and were further edited with GPT under balancing constraints. Across the four positive target reactions in each block, C2 contained two clap and two cheer reactions. Using these balanced annotations as a base, C1 retained the same reaction timings and verbal reactions without bodily reactions. For C3, the four target reactions were replaced with two arm pats and two shoulder pats, whereas C4 used two high-five and two fist-bump invitations.

For each clip, the condition-specific annotations retained the same target events and scheduled reaction onsets. All annotations were reviewed by the researchers before use. The resulting verbal reactions were synthesized using ElevenLabs V3\footnote{ElevenLabs Text-to-Speech: \url{https://elevenlabs.io/docs/overview/capabilities/text-to-speech}}. A summary of the annotation prompt and output format is provided in Appendix~\ref{app:annotation_prompt} and the full prompt is included in the supplementary materials.

\subsection{Safety Considerations}
Because the study involved physical interaction in close proximity to participants, safety was treated as an important constraint in the system design. Throughout all experiments, the Unitree G1 was secured to a support stand to reduce the risk of falling. To reduce the risk of injury in the event of physical contact with participants, the joint stiffness and damping gains (\(K_p\) and \(K_d\)) were tuned to increase compliance during potential human contact. In addition, a software-level emergency stop was implemented to immediately stop the robot in the event of abnormal motion, and researchers were positioned behind the robot throughout the experiment to intervene when necessary.

\subsection{Pilot Study} 
We conducted an iterative pilot study with five participants to identify potential difficulties in interpreting the intended differences between conditions and to refine the interactions accordingly. 
Some participants described the verbal reactions as overly mild and the response timing as too immediate. We revised the utterances to include more colloquial and context-appropriate expressions, including mild slang, and introduced a short delay (0.5s) between the game event and the robot's reaction. In C1, participants generally interpreted the absence of bodily reactions as part of the intended verbal reactions not as inactivity or malfunction, so we retained the behavior without further modification. In C2, as the cheering motion was sometimes difficult to notice, we increased its salience. In C3, some participants initially had difficulty interpreting the robot's intended action and its social meaning. We increased the motion speed, which had initially been set conservatively for safety, and aligned the onset of the accompanying utterance with the beginning of the touch interaction. In C4, participants reported that the robot sometimes withdrew its hand too quickly before they had a chance to respond. We revised the interaction termination so that the robot kept its hand extended until the participant responded or up to 5 seconds after reaching the target position. The system registered a response when the estimated distance between the participant's hand and the robot's hand fell below 15 cm.

Because the pilot was conducted iteratively, later participants experienced revised versions of these behaviors. The final two pilot participants did not report notable difficulties in interpreting the speech, bodily behaviors, or physical interactions. We used these revised behaviors in the main study.
\section{User Study}

\subsection{Participants}
We recruited 20 participants from a local community. Participants included 10 males and 10 females, all aged 19 to 34 years ($M = 24.4$, $SD = 3.86$). Participants received approximately USD 20 as compensation for their participation. Participants completed a pre-study questionnaire on a 7-point scale (1 = Strongly disagree, 7 = Strongly agree). Self-reported baseball viewing frequency ranged from approximately once per month to four or more times per week. Participants' self-reported understanding of baseball ranged from 3 to 7 on a 7-point scale ($M = 5.85$, $SD = 1.23$). Familiarity with interacting with robots was relatively limited, with ratings ranging from 1 to 4 on a 7-point scale ($M = 2.00$, $SD = 0.97$). Comfort with being physically touched by a robot varied across participants ($M = 4.35$, $SD = 1.57$), also measured on a 7-point scale. Detailed participant demographics and background information are reported in Appendix~\ref{app:demographics}.

\subsection{Procedure}

Participants first provided informed consent and completed a pre-study questionnaire collecting demographic and background information, including baseball viewing experience, co-viewing preferences and habits, familiarity with interacting with robots, and comfort with being physically touched by a robot. Following prior work~\cite{willemse2019social}, participants completed a brief familiarization session before the main study.

During familiarization, participants were introduced to the range of robot behaviors that could occur during the experiment. To avoid revealing information about the main-study stimuli, participants did not view any video clips, and each robot behavior was demonstrated with a generic verbal reaction. Participants experienced all bodily behaviors used in the study, including gestural reactions and physical interactions such as patting and high-fiving. They were informed that the robot could either invite them to interact or touch them, but no specific instructions were given about whether or how they should respond to these interactions during the study. Under the experimenter's guidance, participants were then given additional time to touch the robot and gently interact with its arms and hands. The familiarization session was intended to reduce novelty or surprise associated with encountering the robot's behaviors for the first time, rather than to train participants on how they should respond during the study. The session lasted approximately five minutes.

We used a within-subjects design in which each participant experienced all four conditions. The stimulus pool consisted of 16 baseball clips extracted from games involving a designated national team that the robot was configured to support. All clips depicted positive outcomes for that team and were organized into four event categories: home runs, doubles, double plays, and strikeouts, with four clips in each category. We divided the clips into four stimulus sets, each containing one clip from each category. Each participant viewed one stimulus set per condition, resulting in four clips per condition.

Condition order and stimulus-set assignment were counterbalanced using separate schedules. We used four balanced Latin-square sequences for condition order and separately rotated the four stimulus sets across conditions. This varied both the presentation position of each condition and the baseball content paired with it across participants. The order of the four event categories within each stimulus set was generated before the study using a constrained-random schedule. The scheduling constraints and complete presentation schedule are provided in Appendix~\ref{app:counterbalancing}.

Within each condition, participants watched the four clips with the robot and completed a short clip-level questionnaire immediately after each clip. After all four clips in a condition, they completed a condition-level questionnaire, followed by a brief interview capturing their impressions of that condition. After completing all four conditions, participants took part in a final semi-structured interview focusing on comparisons across conditions, preferences for different forms of interaction, and overall impressions. During the interview, participants also provided an overall preference ranking of the four conditions. Interviews were audio-recorded and transcribed for analysis. Throughout each session, the participant was recorded with the front-facing Azure Kinect RGB video for the gaze coding described below. The complete study session lasted approximately one hour. The study protocol was reviewed and approved by our Institutional Review Board (IRB).

\subsection{Measures}

\subsubsection{Clip-Level Questionnaire.} Immediately after each clip, participants rated five study-specific items about the robot's reaction  to the game event. \textit{Momentary Co-Experience} assessed whether participants felt they had shared that particular moment of the game with the robot. \textit{Contextual Fit} assessed whether the reaction suited what had just happened in the game, whereas \textit{Clarity} assessed whether participants understood what the robot was trying to express. \textit{Naturalness} and \textit{Perceived Robot Excitement} assessed how natural the reaction felt and how excited the robot appeared, respectively. We analyzed each item separately.

\subsubsection{Condition-Level Questionnaire.}
After each four-clip condition, participants completed a 15-item questionnaire. Four items adapted from the IMI Interest/Enjoyment subscale~\cite{ryan1983relation} were averaged to compute \textit{Enjoyment}, after reverse-coding the boredom item. Building on prior research on agents as co-viewing companions~\cite{kim2025bleacherbot}, we measured \textit{Social Presence} as the mean of three study-specific items: \textit{Social Partner} (perceiving the robot as a partner), \textit{Co-Presence} (mutual awareness while viewing), and \textit{Robot Aware} (the robot's awareness of the viewer). Unlike clip-level \textit{Momentary Co-Experience}, this measure captured the overall co-viewing relationship.

The remaining eight study-specific items were analyzed individually: \textit{Desire for Emotional Sharing} and \textit{Emotional Sharing} distinguished desired from experienced emotional sharing; \textit{Response Pressure} and \textit{Distraction} assessed felt obligation to respond and interference with viewing; \textit{Comfort} and \textit{Immersion} assessed comfort and game immersion; and \textit{Game Understanding} and \textit{Robot Focus} assessed the robot's perceived understanding of and attention to the game.

All items used a 7-point agreement scale (1 = Strongly disagree, 7 = Strongly agree; Appendix~\ref{app:questionnaire}). Participation roles were interpreted from the available actions and interview accounts rather than directly measured. Similarly, clip-level \textit{Clarity} assessed understanding of the robot's expression, while interviews informed whether viewers understood what response was expected.

\subsubsection{Robot-Directed Gaze.}
To complement participants' self-reported experience with a behavioral measure of visual orientation toward the robot, we estimated gaze from the recorded videos at 5 fps using GazeLLE~\cite{ryan2025gazelle}. Each frame was classified as \textsc{robot}, \textsc{not\_robot}, or \textsc{unknown}, and we computed the proportion of valid time in each clip during which participants looked toward the robot. Frames in which the face could not be localized were excluded (mean 0.2\% per clip, maximum 5.9\%). After a three-frame median filter, a frame was classified as robot when the in-frame gaze score was at least 0.10 and either the peak gaze location fell within the robot ROI or the robot-region score was at least 0.50.

Two authors independently annotated 64 clips from participants 1-4 (P1-P4) at the same frame rate, showing high inter-rater agreement ($\kappa=.93$). P1 was used to select the classifier thresholds and smoothing parameters, which were then fixed and evaluated on the held-out P2-P4 clips. The classifier achieved $\kappa=.85$ and $.82$ relative to the two annotators, respectively. Relative to the first annotator, precision was .91, recall .81, and F1 .86. We defined robot-directed gaze as gaze falling on the robot's body. Because participants in C3 sometimes directed their gaze toward the contact site on their own arm or shoulder instead of toward the robot, our measure may conservatively underestimate interaction-related gaze shifts. Additional details on gaze classification and validation are provided in Appendix~\ref{app:gaze-details}.

\subsection{Analysis}

\paragraph{\textbf{Questionnaire and preference analyses.}}
We analyzed each questionnaire measure separately using linear mixed-effects models. For clip-level measures, individual clip responses were used as the unit of analysis. Condition and presentation order were included as four-level categorical fixed effects, with presentation order accounting for changes over the course of the session. Presentation order indicated whether a participant encountered a given condition first, second, third, or fourth in the session, not the position of an individual clip within that condition. We refer to the four clips experienced by a participant under one condition as a condition block. Random intercepts were included for participant, condition block nested within participant, and stimulus clip to account for participant-level, block-level, and clip-level variability, respectively. For condition-level measures, models included condition and the same categorical presentation-order factor as fixed effects, with participant as a random intercept.

We evaluated condition and presentation-order effects using likelihood-ratio tests between nested models fitted with maximum likelihood. Each full model was compared with a reduced model omitting the fixed effect of interest while retaining the other fixed effect and the same random-effects structure. For measures with a significant condition effect, we conducted all pairwise comparisons of estimated marginal means and applied Holm correction separately within each measure. Pairwise effects are reported as differences in estimated marginal means ($\Delta$) on the original response scale with pointwise 95\% confidence intervals and $p$-values are Holm-corrected. Full pairwise estimated marginal mean contrasts for questionnaire measures are provided in the supplementary materials.

Additionally, to explore potential novelty effects of embodied reactions, we examined whether the difference between the voice-only condition (C1) and the embodied conditions (C2-C4) changed across block positions. For each measure, we fitted an additional linear mixed-effects model using the same observations and random-effects structure described above, but with embodiment (C1 vs C2-C4), presentation order (treated as a continuous variable coded from 1 to 4), and their interaction as fixed effects. The interaction tested whether the C1-versus-embodied contrast changed linearly with presentation order. We evaluated this interaction using likelihood-ratio tests between nested models fitted with maximum likelihood.

Preference rankings were analyzed separately using a Friedman test. Following a significant omnibus result, we conducted all six pairwise Wilcoxon signed-rank comparisons with Holm correction. Reported pairwise $p$-values for both questionnaire and preference analyses are Holm-corrected. We also explored whether final preference rankings varied across presentation positions using a Friedman test.

\paragraph{\textbf{Robot-directed gaze analysis.}}
For condition-level gaze analysis, we pooled valid frames across the four clips within each participant and condition. Because many participants had a robot-directed gaze proportion of zero in C1 and C2, the resulting distributions exhibited substantial floor effects and were poorly suited to the linear mixed-effects models used for the questionnaire measures. We analyzed condition differences using a Friedman test. Following a significant omnibus result, we conducted all six pairwise Wilcoxon signed-rank comparisons with Holm correction.

We also conducted an exploratory analysis examining associations between robot-directed gaze and condition-level questionnaire measures. Gaze proportions and questionnaire responses were centered within participant before computing Pearson correlations across conditions. We separately examined whether robot-directed gaze varied across presentation positions using a Friedman test, and additionally described robot-directed gaze in three-second windows before and after annotated reaction onset (Appendix~\ref{app:gaze-reaction-onset}).

\paragraph{\textbf{Individual-difference analyses.}}
We conducted exploratory Spearman rank-correlation analyses to examine associations between selected pre-study physical-interaction measures and participants' evaluations of C3 and C4. We examined whether habitual arm/shoulder patting during social sports viewing was associated with preference for C3 and whether habitual high-fiving/fist-bumping was associated with preference for C4. Holm correction was applied jointly to the two corresponding $p$-values.

We also examined associations between Robot Touch Acceptance and each condition's preference ranking and ten condition-level questionnaire measures. For these analyses, Holm correction was applied separately within C3 and C4 across the 11 outcomes within each condition.

\paragraph{\textbf{Interview analysis.}}
We conducted a descriptive review of the interview transcripts to identify recurring perspectives on participants' experiences of the robot's reactions and comparisons across conditions. For each perspective, we counted the number of unique participants who explicitly expressed it. The resulting interpretations were subsequently reviewed by other members of the research team. Counts are descriptive and may overlap across perspectives.
\section{Results}
Our findings provide two complementary answers to the research questions. For RQ1, bodily reactions enhanced momentary co-experience and enjoyment, while viewer-involving interactions further strengthened social presence and increased response pressure without significant additional gains in enjoyment or immersion; joint physical interaction was most frequently preferred (Secs.~5.1-5.5). For RQ2, participants interpreted these reactions as different forms of involvement, from observing the robot's expressions to receiving physical contact or completing joint gestures. These forms of participation offered opportunities to share reactions but also introduced expectations to respond and concerns about the appropriateness of physical contact (interview findings in Sec.~5.2; further discussed in Secs.~6.1-6.3).

\begin{figure*}[!t]
\includegraphics[width=0.8\textwidth]{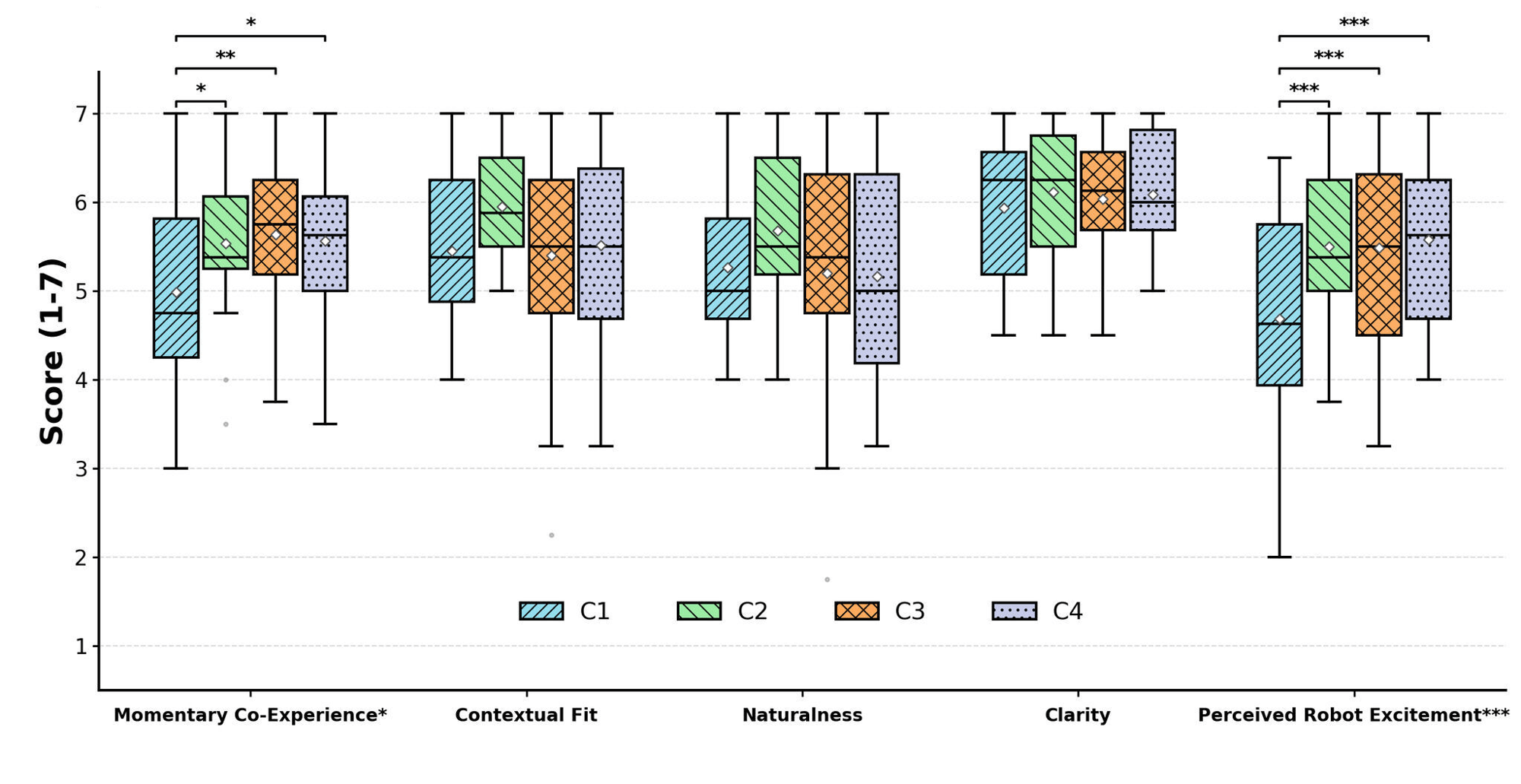}
\caption{Clip-level evaluations of the robot’s reactions across the four conditions. Participants rated each clip on Momentary Co-Experience, Contextual Fit, Naturalness, Clarity, and Perceived Robot Excitement using 7-point Likert scales. Asterisks next to measure names indicate significant overall condition effects, while brackets indicate significant Holm-corrected pairwise comparisons. ($*p<.05, **p<.01, ***p<.001$).}
\Description{Boxplots comparing the four co-viewing conditions on five clip-level measures rated from 1 to 7. Momentary Co-Experience and Perceived Robot Excitement show significant condition effects, with all three embodied conditions generally rated higher than the voice-only condition. Contextual Fit, Naturalness, and Clarity show no significant overall condition effects.}
\label{fig:cliplevel}
\end{figure*}

\subsection{Momentary Perception of Robot Reactions}

Descriptive statistics were computed from each participant's mean rating across the four clips within each condition. Mixed-effects models showed significant condition effects for Momentary Co-Experience ($\chi^2(3)=11.35$, $p=.010$) and Perceived Robot Excitement ($\chi^2(3)=25.23$, $p<.001$). Momentary Co-Experience was higher in C2 ($\Delta=0.55$, CI $[0.15,0.95]$, $p=.031$), C3 ($\Delta=0.65$, CI $[0.25,1.05]$, $p=.010$), and C4 ($\Delta=0.58$, CI $[0.17,0.98]$, $p=.027$) than in C1. Perceived Robot Excitement showed a similar pattern, with C2-C4 exceeding C1 by $0.80$-$0.89$ points (all $p<.001$). Differences among C2-C4 were small and non-significant on both measures. No significant condition effects were found for Contextual Fit ($p=.094$), Naturalness ($p=.125$), or Clarity ($p=.661$). Together, these results indicate that adding bodily participation increased participants' sense of experiencing game moments with the robot and made the robot appear more excited, without detectable differences among the three embodied configurations. Detailed results for all clip-level measures are provided in Appendix~\ref{app:detailedcliplevelresults}.

\subsection{Overall Co-viewing Experience}

Internal consistency was assessed separately within each condition for the two composite measures. Across C1-C4, Cronbach's $\alpha$ ranged from .656 to .942 for Enjoyment and from .738 to .837 for Social Presence. Complete questionnaire items are provided in Appendix~\ref{app:conditionquestionnaire}.

Mixed-effects model analyses showed significant condition effects for Enjoyment ($\chi^2(3)=14.16$, $p=.003$), Emotional Sharing ($\chi^2(3)=9.80$, $p=.020$), Distraction ($\chi^2(3)=13.02$, $p=.005$), Response Pressure ($\chi^2(3)=32.00$, $p<.001$), and Social Presence ($\chi^2(3)=37.87$, $p<.001$). Enjoyment was higher in all three embodied conditions than in C1: C2 ($\Delta=0.83$, CI=$[0.25,1.40]$, $p=.025$), C3 ($\Delta=0.78$, CI=$[0.20,1.35]$, $p=.034$), and C4 ($\Delta=1.13$, CI=$[0.55,1.70]$, $p<.001$). No significant differences were detected among C2-C4.

Social Presence showed a different pattern. C3 and C4, which directly involved the viewer, were higher than both C1 and C2. Relative to C1, Social Presence was higher in C3 ($\Delta=1.22$, CI=$[0.75,1.68]$, $p<.001$) and C4 ($\Delta=1.37$, CI=$[0.90,1.83]$, $p<.001$); relative to C2, it was also higher in C3 ($\Delta=1.03$, CI=$[0.57,1.50]$, $p<.001$) and C4 ($\Delta=1.18$, CI=$[0.72,1.65]$, $p<.001$). C3 and C4 did not significantly differ. Participants' descriptions reflected this distinction: P13 described C1 and C2 as watching and reacting separately, whereas C4 felt more mutually shared, and P9 similarly described C3 and C4 as creating a stronger sense of watching together because the robot directly included the viewer in its reactions. For Emotional Sharing, the only significant pairwise difference was between C4 and C1 ($\Delta=1.10$, CI=$[0.41,1.79]$, $p=.010$). Desire for Emotional Sharing did not significantly differ across conditions ($p=.699$).

C3 produced greater Distraction than C1 ($\Delta=0.90$, CI=$[0.30,1.50]$, $p=.016$) and C2 ($\Delta=1.05$, CI=$[0.45,1.65]$, $p=.003$). Some participants associated this disruption with the unpredictability of robot-initiated touch: P3 described becoming aware that the robot might turn and touch them after an event, interrupting the flow of viewing, while P12 similarly described uncertainty about when contact would occur.

Response Pressure was higher in C3 and C4 than in C1 and C2. Relative to C1, it increased in C3 ($\Delta=1.40$, CI=$[0.81,1.99]$, $p<.001$) and C4 ($\Delta=1.70$, CI=$[1.11,2.29]$, $p<.001$); relative to C2, it was also higher in C3 ($\Delta=0.95$, CI=$[0.36,1.54]$, $p=.005$) and C4 ($\Delta=1.25$, CI=$[0.66,1.84]$, $p<.001$). C3 and C4 did not significantly differ. Six participants reported that their participation in C4 was partly motivated by a sense of obligation, while two participants described uncertainty about how to respond in C3. Participants responded to 79 of the 80 invitations in C4; the only non-response was intentional. No significant condition effects were detected for Comfort, Game Understanding, Immersion, or Robot Focus. Detailed descriptive statistics and omnibus test results for all condition-level measures are provided in Appendix~\ref{app:condition-detailed}.

\begin{figure*}[t]
\includegraphics[width=0.8\textwidth]{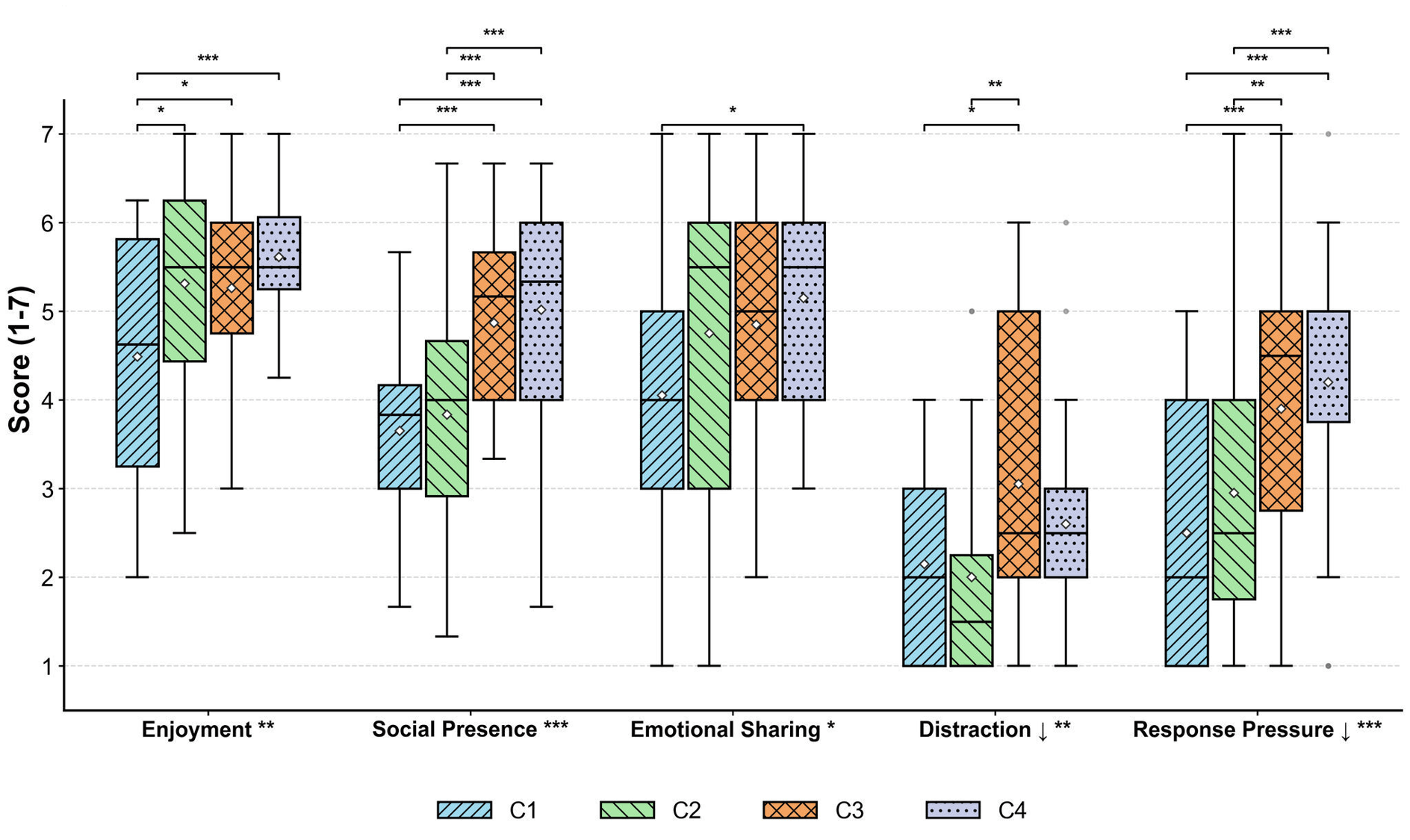}
\caption{Condition-level evaluations of the overall co-viewing experience across the four conditions. Measures include Enjoyment, Social Presence, Emotional Sharing, Distraction, and Response Pressure. Lower Distraction and Response Pressure scores indicate less perceived distraction and less pressure to respond, respectively. Asterisks next to measure names indicate significant overall condition effects, while brackets indicate significant Holm-corrected pairwise comparisons. ($*p<.05, **p<.01, ***p<.001$).}
\Description{Boxplots comparing the four co-viewing conditions on five condition-level measures rated from 1 to 7. Enjoyment is higher in all three embodied conditions than in C1. Social Presence is higher in the viewer-involving conditions C3 and C4 than in C1 and C2. Emotional Sharing is higher in C4 than in C1. Distraction is highest in C3, which is rated significantly higher than C1 and C2. Response Pressure is higher in C3 and C4 than in C1 and C2. Lower scores indicate less Distraction and less Response Pressure.}
\label{fig:conditionlevel}
\end{figure*}

\subsection{Robot-Directed Gaze}
\label{sec:gaze-results}

Participants rarely looked toward the robot in C1 ($M=0.72\%$, $SD=1.01\%$) and C2 ($M=1.22\%$, $SD=1.51\%$), whereas robot-directed gaze increased substantially in C3 ($M=7.20\%$, $SD=3.53\%$) and C4 ($M=9.21\%$, $SD=4.27\%$). Eleven of 20 participants never looked toward the robot in C1 and six never did in C2, whereas every participant looked at least once in both C3 and C4.

A Friedman test showed a significant effect of condition on robot-directed gaze ($\chi^2(3)=50.51$, $p<.001$, Kendall's $W=.84$). Holm-corrected pairwise comparisons showed that C3 and C4 both produced more robot-directed gaze than C1 and C2 (all $p<.001$). C1 and C2 did not significantly differ ($p=.097$), nor did C3 and C4 ($p=.097$). Thus, participants visually oriented toward the robot substantially more in the two configurations that directly involved the viewer than when the robot reacted verbally or expressed its own bodily reactions. Even in C4, however, participants spent over 90\% of clip time looking away from the robot.

Notably, robot-directed gaze did not follow the same descriptive pattern as self-reported Distraction. C4 showed the highest mean whole-clip gaze, whereas C3 showed significantly higher Distraction than C1 and C2. The reaction-onset analysis revealed a different temporal pattern: gaze increased from 0.13\% to 35.83\% in C3, compared with 0.67\% to 12.83\% in C4, across three-second windows before and after reaction onset (Appendix~\ref{app:gaze-reaction-onset}). Thus, C3 showed a larger immediate post-onset increase despite its lower whole-clip gaze proportion.

In the exploratory correlation analysis, robot-directed gaze was more strongly associated with Social Presence ($r=.57$) and Response Pressure ($r=.50$) than with Distraction ($r=.26$) or Immersion ($r=.06$). Together, these findings suggest that whole-clip gaze alone does not capture when viewers orient toward the robot during physical interaction. Such orientation may reflect interpreting or coordinating the robot's actions rather than distraction alone.

\subsection{Effects of Presentation Order}
At the clip level, Naturalness showed a significant presentation-order effect ($\chi^2(3)=8.59$, $p=.035$). Descriptive mean ratings increased across block positions (first: $M=5.08$; second: $M=5.22$; third: $M=5.25$; fourth: $M=5.75$). At the condition level, significant presentation-order effects were found for Response Pressure ($\chi^2(3)=38.60$, $p<.001$) and Social Presence ($\chi^2(3)=22.75$, $p<.001$). The descriptive means showed decreasing Response Pressure across block positions (first: $M=4.45$; second: $M=3.65$; third: $M=3.15$; fourth: $M=2.30$) and increasing Social Presence (first: $M=3.65$; second: $M=4.40$; third: $M=4.45$; fourth: $M=4.87$). Significant presentation-order effects were also found for Comfort ($\chi^2(3)=12.03$, $p=.007$), Desire for Emotional Sharing ($\chi^2(3)=8.13$, $p=.043$), and Immersion ($\chi^2(3)=8.28$, $p=.041$). All three measures received their highest mean rating in the fourth block. Robot-directed gaze showed no corresponding variation across presentation positions (first: 4.32\%; second: 5.46\%; third: 4.31\%; fourth: 4.26\%; Friedman $\chi^2(3)=0.14$, $p=.987$). Detailed descriptive statistics are provided in Appendix~\ref{app:detailed-order-effects}.

Additional exploratory analyses of potential novelty effects found no significant narrowing of the C1-versus-embodied contrast with presentation order. Nominally significant positive interaction coefficients were found for Momentary Co-Experience ($\beta=0.56$, $p=.001$) and Perceived Robot Excitement ($\beta=0.35$, $p=.031$) at the clip level, and Enjoyment ($\beta=0.52$, $p=.040$) at the condition level. Across all 15 questionnaire measures, 13 showed positive interaction coefficients, while the negative interactions for Distraction ($\beta=-0.02$, $p=.933$) and Response Pressure ($\beta=-0.31$, $p=.301$) were not significant. Detailed results are provided in Appendix~\ref{app:novelty-analysis-results}. We return to these patterns in the context of repeated interaction in Sec.~\ref{sec:dis-history}.

\subsection{Overall Preference}

A Friedman test showed that participants' overall preference rankings differed significantly across conditions ($\chi^2(3)=9.15$, $p=.027$, Kendall's $W=.153$). C4 received the most favorable average rank ($M=1.90$, $SD=1.12$), followed by C2 ($M=2.43$, $SD=0.96$), C3 ($M=2.55$, $SD=1.15$), and C1 ($M=3.13$, $SD=0.97$), where lower values indicate greater preference. Holm-corrected Wilcoxon signed-rank comparisons showed that C4 was ranked significantly more favorably than C1 ($p=.047$), while no other pairwise differences were significant.

\begin{figure}[t]
\centering
\includegraphics[width=\columnwidth]{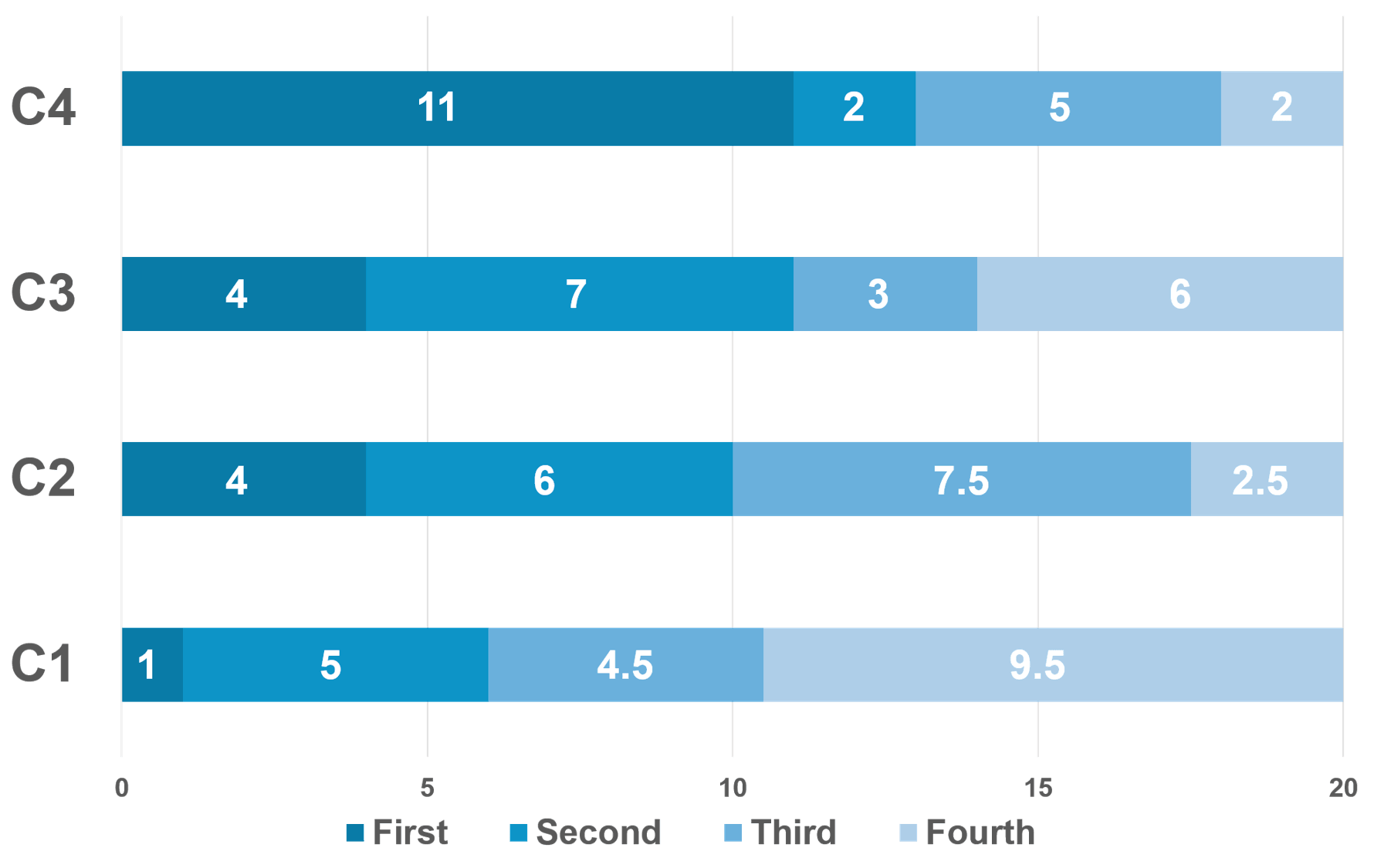}
\caption{Overall preference rankings across the four co-viewing conditions. Each stacked bar shows the distribution of rankings for each condition. Tied rankings were represented using fractional counts equally distributed across the corresponding rank positions.}
\Description{Horizontal stacked bars showing the distribution of first through fourth preference rankings for each condition across 20 participants. C4 received the most first-place rankings, with 11 participants ranking it first, followed by C2 and C3 with 4 each and C1 with 1. C1 received the most fourth-place rankings. Fractional counts in C1 and C2 represent tied rankings distributed across the corresponding rank positions.}
\label{fig:preference}
\end{figure}

C4 was ranked first by 11 participants, compared with 4 participants each for C2 and C3 and 1 participant for C1. The full rank distribution is shown in Fig.~\ref{fig:preference}. Tied rankings were represented using fractional counts equally distributed across the corresponding rank positions. Final preference rankings did not differ significantly across the four presentation positions ($\chi^2(3)=3.66$, $p=.300$, Kendall's $W=.061$).

\subsection{Individual Differences in Responses to Physical Interaction}
\label{sec:individual-diff}

Responses to physical interaction varied substantially across participants. Habitual arm/shoulder patting during social sports viewing was not associated with preference for C3 ($\rho=-.18$, $p=.905$), nor was habitual high-fiving/fist-bumping associated with preference for C4 ($\rho=-.18$, $p=.905$). In contrast, greater Robot Touch Acceptance was associated with more favorable evaluations of C3 after Holm correction. Participants with higher acceptance scores ranked C3 more favorably ($\rho=-.60$, $p=.045$), and reported higher Enjoyment ($\rho=.61$, $p=.040$), higher Comfort ($\rho=.60$, $p=.045$), and lower Distraction ($\rho=-.64$, $p=.028$). No other C3 questionnaire measures showed significant associations with Robot Touch Acceptance after correction. For C4, no associations between Robot Touch Acceptance and either preference or condition-level questionnaire measures remained significant after Holm correction. These exploratory findings suggest that prior acceptance of robot-initiated touch was particularly related to participants' preference for, enjoyment of, comfort with, and distraction from viewer-directed physical interaction, whereas no comparable pattern was observed for joint physical interaction.
\section{Discussion}
We discuss how embodied reactions position viewers within shared interactions, why physical participation can be welcomed or resisted, and how these experiences inform the design of co-viewing interactions that remain compatible with ongoing content.

\subsection{From Bodily Expression to Participation Roles}
The central distinction in our findings was not between verbal and physical behavior alone, but between bodily expression and interpersonal participation. Bodily reactions allowed the robot to express excitement alongside the viewer, whereas viewer-directed and joint physical interactions positioned the viewer within the reaction itself. The latter configurations were associated with stronger social presence, greater response pressure, and more robot-directed gaze, although part of this gaze may have been needed to carry out the physical interaction itself.

One way to interpret this distinction is in terms of the viewer's participation role. In our conditions, the viewer could remain an observer of the robot's reaction (C1, C2), become the recipient of a physical action (C3), or take part in a jointly enacted response (C4). Unlike conversational roles that robots establish through gaze~\cite{mutlu2009footing}, these roles were constituted through bodily action while both human and robot remained oriented toward the game.

Participants' descriptions were consistent with this interpretation. 15 of the 20 participants described the difference between C1/C2 and C3/C4 in social rather than behavioral terms. P10 compared the robot's verbal reactions in C1 to radio commentary or a broadcast. Bodily reactions in C2 made the robot appear more engaged in the game (P15, P17), yet its reactions remained self-contained. P13 explicitly described C1 and C2 as "watching separately" and "reacting separately." When the robot directed its reactions toward the viewer, participants described being included in them. P9 felt that C3 and C4 created a stronger sense of watching together because the robot directly included the participant in its reactions. C4 was described as more mutually shared (P13) and as making the robot feel like "a friend who came to watch together" (P10), and P17 noted being physically drawn into the reaction. Whether such inclusion was welcome, however, varied across participants, particularly for robot-initiated touch (Sec.~\ref{sec:relational}).

Here, we suggest treating the viewer's participation role as a design dimension of embodied co-viewing. In our study, higher social presence in C3 and C4 was accompanied by greater response pressure, even though we did not detect a condition effect on game immersion. The design question is therefore how to support involvement with the robot while leaving room for engagement in the shared primary activity. This question also motivates future investigations in other shared activities, such as  learning, exercise, or collaborative creative work. Whether a particular form of interpersonal participation is appropriate may depend on the viewer's relationship with the robot, which we discuss next.

\subsection{Relational Appropriateness of Physical Participation}
\label{sec:relational}
Viewer-directed physical interaction highlights that the appropriateness of bodily participation depends not only on the action itself, but also on the relationship in which it occurs. Participants often recognized arm and shoulder patting as behaviors that could occur while watching sports with friends or acquaintances. Yet the same actions could feel unfamiliar, intrusive, or unpredictable when initiated by the humanoid, consistent with social-touch research emphasizing relational context and familiarity~\cite{saarinen2021social}.

The interviews reflected a tension between the familiarity of the behavior and the unfamiliarity of its initiator. Twelve participants associated C3 with behaviors they might use with friends, intimacy, or a stronger sense of reacting together. At the same time, 15 participants mentioned unfamiliarity, surprise, discomfort, unpredictability, coerciveness, or disruption of the viewing flow. These experiences were not mutually exclusive: seven participants explicitly described both positive and negative aspects. P9, for example, reported that C3 produced the strongest sense of watching together while still finding the robot’s touch unfamiliar. These responses suggest that robot-initiated touch could strengthen the sense of watching together, even when the contact felt unfamiliar or uncomfortable.

Participants interpreted the same behavior through different expectations of co-viewing and interpersonal contact. For P15, shoulder tapping resembled how they watched baseball with others, whereas P14 rejected C3 because the robot initiated contact regardless of the user's intention, and suggested that such touch might become acceptable only after sufficient rapport. Preference rankings reflected the same division. Eleven participants placed C3 among their top two conditions, while six ranked it last.

Our exploratory individual-difference results also suggest that familiarity with a behavior and acceptance of its initiator should not be treated as equivalent. As reported in Sec.~\ref{sec:individual-diff}, participants' prior willingness to be touched by a robot was associated with more favorable preference rankings, higher Enjoyment and Comfort, and lower Distraction in C3. These associations complement the interview responses in which gestures recognized as familiar forms of human co-viewing still felt unfamiliar or unwelcome when initiated by the humanoid.

Thus, the design question is not which form of touch is inherently better, but how viewers interpret physical contact in context. Although prior work found positive responses to robot-initiated touch without extensive bonding~\cite{willemse2019social}, our findings show that even familiar co-viewing gestures can raise questions about why the robot initiates contact, whether it is appropriate for the relationship, and what response is expected. Physical contact does not carry a fixed social meaning. Its interpretation depends on the relationship and the unfolding interaction. This motivates designing participation that viewers can understand and negotiate.

\subsection{Designing Legible and Negotiable Participation}
Making participation legible matters when the robot invites bodily involvement. In C4, a high-five or fist bump was proposed through a recognizable gesture, explicit verbal invitation, and waiting. P6 found the expected response clearer than in C3, where the appropriate response was uncertain. Because these features varied together, we interpret their combined configuration rather than isolating a single mechanism.

However, legibility is not the same as feeling free to decline. Participants responded to 79 of 80 C4 invitations, but C4 also elicited more Response Pressure than C1 and C2. P7 expected the robot to keep its hand raised without a response. P12 ranked C4 first despite feeling obliged to respond, while P13 contrasted the option to reciprocate in C4 with unsolicited contact in C3. These accounts show that preferred interaction and felt obligation can coexist; high uptake does not necessarily imply a comfortable option to decline.

We therefore propose three connected design considerations for future embodied co-viewers. Participation should be legible so viewers know what is proposed, negotiable so a non-response can end the exchange without burdening the viewer, and preserve continuity with the primary viewing activity. P3 described anticipation of unexpected touch as interrupting the viewing flow, and P12 was uncertain about when contact would occur. Together, these accounts motivate designing both the initiation and ending of bodily exchanges around the viewer's ability to follow shared content. The success of participation should be judged not only by response rates but also by meaningful choice and compatibility with ongoing viewing.

\subsection{Embodied Participation Across Repeated Interaction}
\label{sec:dis-history}
The presentation-order patterns are consistent with the possibility that familiarity with the humanoid may change the social demands of co-viewing without diminishing the sense of watching together. Across successive blocks, Social Presence increased while Response Pressure decreased, suggesting that viewers could feel more connected to the robot even as responding to it became less demanding. At the same time, the additional novelty analysis showed no significant narrowing of the C1-versus-embodied contrast. Within the session, the advantages of embodied reactions thus did not appear confined to initial encounters, although, because all conditions were experienced in a single session, these patterns may also reflect general familiarization, carryover, or contrast with previously experienced conditions rather than a durable advantage~\cite{matheus2025long}.

However, becoming familiar with a robot's reactions did not necessarily make every behavior more enjoyable or meaningful. P2 initially questioned why the robot touched them in C3 but gradually came to understand it as part of the robot's expressive behavior. P8 similarly moved from responding to C4 because the robot was waiting to anticipating its gestures as meaningful reactions to the game. Yet P8 also described repeated C3 movements as mechanical and disruptive to their excitement. These accounts reveal a tension between predictability and meaningful participation. Familiarity can help viewers understand and anticipate the robot's actions, while repeated behaviors can also come to feel mechanical rather than socially meaningful. For embodied co-viewing, the challenge is not simply to make reactions familiar, but to preserve their meaning as responses to the unfolding shared experience.

\section{Limitations and Future Work}
While our study offers insights into sports co-viewing with a humanoid robot, several limitations suggest directions for future work.

First, our conditions represented socially meaningful behavior configurations rather than orthogonal manipulations of participation roles. As shown in Table~\ref{tab:condition_comparison}, anticipatory expressions, action types, physical contact, invitations, and response requirements varied across conditions. Consequently, the observed differences cannot be attributed independently to participation roles or individual behavioral factors. Future work should isolate these factors through more controlled manipulations.

Second, the robot executed pre-annotated reactions at scheduled events in short 20-30-second clips. Our findings therefore concern scripted co-reactions to salient moments rather than adaptive participation during sustained viewing. Future work should examine how reaction frequency, repetition, habituation, and interaction timing unfold during longer or in-the-wild co-viewing sessions.

Third, our study focused on positive game outcomes, with interpersonal physical interactions designed for celebratory moments. Sports co-viewing also involves disappointment, frustration, suspense, and other negative or ambiguous affective states, in which the same physical behaviors may carry different meanings. Future work should examine how humanoid co-viewers employ bodily and physical interaction across a broader range of emotional contexts.

Finally, several aspects of our study limit the generalizability and strength of the conclusions. The study-specific single-item measures and the Social Presence composite have not undergone independent psychometric validation. The adapted Enjoyment measure also showed lower internal consistency in C4 ($\alpha=.656$). Also, our robot-directed gaze measure captured visual orientation toward the robot rather than all interaction-related gaze shifts. Although participants watched their own national team, we did not assess their support for the team, which may have shaped their responses to the robot's celebratory reactions. In addition, participants were aged 19-34, were recruited from a single local community, and had limited prior experience interacting with robots. Responses to physical interaction may differ across age groups and cultural contexts with different norms around touch. Future work should incorporate validated social presence scales, other established measures, and explicit measures of perceived participation roles with larger and more diverse samples.
\section{Conclusion}
Through a study with 20 participants, we examined how a physically co-present humanoid's reactions shape sports co-viewing. Compared with voice-only reactions, bodily expression enhanced momentary co-experience, perceived robot excitement, and enjoyment. Viewer-involving interactions further strengthened social presence, while also introducing response pressure. Viewer-directed physical interaction was more distracting than verbal or self-directed reactions, whereas joint physical interaction was most frequently preferred. Participants mentioned that these interactions offered different opportunities and expectations for participation, from observing the robot's reactions to receiving physical contact or completing joint gestures. Together, these findings suggest that embodied co-viewing is not simply about how a robot expresses its reactions, but also about how it involves viewers in shared moments. Embodied co-viewers should therefore support participation that viewers can understand, accept, or decline while remaining engaged with shared content.

\section*{Disclosure of Generative AI Use}
The authors used generative AI tools (GPT Astra and Claude Opus) to assist with manuscript drafting, language refinement, and background removal in Figure 1. The authors reviewed and edited all AI-assisted content and take full responsibility for the final manuscript.

\begin{acks}
This research was financially supported by the Ministry of Trade, Industry, and Energy (MOTIE), Korea, under the “Global Industrial Technology Cooperation Center program” supervised by the Korea Institute for Advancement of Technology (KIAT) (Grant No. P0028435) (Contribution Rate: 60\%). This work was also supported by the National Research Foundation of Korea(NRF) grant funded by the Korea government(MSIT) (RS-2025-16902996) (Contribution Rate: 30\%). This work was also supported by Institute of Information \& communications Technology Planning \& Evaluation (IITP) grant funded by the Korea government (MSIT) (No.2019–0–01842, Artificial Intelligence Graduate School Program (GIST)) (Contribution Rate: 10\%).
\end{acks}
\bibliographystyle{ACM-Reference-Format}
\bibliography{sample-base}
\appendix
\onecolumn
\appendix
\section{Reaction Annotation Prompt Summary}
\label{app:annotation_prompt}

The following summarizes the instructions provided to GPT-5.6 Sol for generating the base reaction annotations. For brevity, the complete prompt is provided in the supplementary materials.

\begin{itemize}
    \item \textbf{Input and perspective.} Each input was a pre-segmented baseball clip containing one primary episode. The model analyzed both visual and audio information with web access enabled and adopted the perspective of a supporter of the designated team.

    \item \textbf{Annotation goal.} Instead of exhaustively describing the play, the model was instructed to identify sparse moments at which a human co-viewer would naturally react. A new event was created only when newly available information, tension, outcome state, emotion, or an appropriate verbal or bodily reaction meaningfully changed.

    \item \textbf{Temporal annotation.} Each event contained \texttt{start\_time}, \texttt{reaction\_time}, and \texttt{end\_time}. The model was instructed to identify the actual reaction trigger independently without defaulting to the beginning of an event as the reaction time. The interval from \texttt{reaction\_time} to \texttt{end\_time} was normally required to be at least 3.5 seconds, with 3.0 seconds allowed for distinct events that could not reasonably be merged.

    \item \textbf{Context.} The \texttt{context} field described only information newly observable at the reaction moment. Previously established information and outcomes occurring later in the clip were not to be included.

    \item \textbf{Outcome state.} Events were categorized as \texttt{pending}, \texttt{confirmed}, or \texttt{aftermath}. \texttt{confirmed} was used only when a new outcome first became known.

    \item \textbf{Tension.} Tension represented uncertainty and anticipation, not emotional intensity, and ranged from 1 to 3 for unresolved situations. Confirmed and aftermath events used \texttt{tension = 0}.

    \item \textbf{Emotion.} Pending events primarily used \texttt{neutral}, \texttt{curious}, or \texttt{excited}. Positive and negative confirmed outcomes were mapped primarily to \texttt{happy} and \texttt{sad}, respectively.

    \item \textbf{Posture vocabulary.} Posture was restricted to \texttt{neutral}, \texttt{lean\_forward}, and \texttt{lean\_backward}.

    \item \textbf{Gesture vocabulary.} Base gestures were restricted to \texttt{gathering\_hands}, \texttt{clap}, and \texttt{cheer}. The model was instructed to avoid excessive repetition of the same gesture.

    \item \textbf{Speech.} Speech consisted of short, context-appropriate fan reactions using natural baseball terminology and informal expressions. Important pending moments, confirmed outcomes, and major changes in game state were required to include verbal reactions.

    \item \textbf{Validation checklist.} Before producing the final annotation, the model was instructed to verify that each event contained a single reaction point, that reaction timing was independently identified, that future outcomes were not leaked into the context, and that speech and gestures were not unnecessarily repeated.
\end{itemize}

The resulting annotation followed the structure below:

\begin{verbatim}
{
  "video": "input_video_path",
  "events": [
    {
      "start_time": 135.0,
      "reaction_time": 136.7,
      "end_time": 140.7,
      "context": "A hard-hit ball is traveling toward the outfield and the outcome remains uncertain.",
      "tension": 3,
      "emotion": "curious",
      "outcome_state": "pending",
      "speech": "Oh, is that getting through?",
      "posture": "neutral",
      "gesture": "gathering_hands"
    }
  ]
}
\end{verbatim}

\section{Demographic Information of Participants}
\label{app:demographics}
\begin{table}[!h]
\centering
\caption{Participant demographics and pre-study questionnaire responses. All pre-study questionnaire items (Q1-Q9) were rated on 7-point scales. (1 = Strongly disagree, 7 = Strongly agree)}
\label{tab:participant_demographics}
\Description{Participant demographics and pre-study questionnaire responses for 20 participants. The sample includes 10 male and 10 female participants ranging in age from 19 to 34. Columns Q1 through Q9 report individual responses on 7-point scales covering co-viewing habits, physical interaction habits, baseball understanding, robot familiarity, and acceptance of robot touch.}
\begin{tabular}{cccccccccccc}
\toprule
\textbf{Participant} &
\textbf{Age} &
\textbf{Gender} &
\textbf{Q1} &
\textbf{Q2} &
\textbf{Q3} &
\textbf{Q4} &
\textbf{Q5} &
\textbf{Q6} &
\textbf{Q7} &
\textbf{Q8} &
\textbf{Q9} \\
\midrule
P1  & 24 & M & 5 & 6 & 7 & 2 & 4 & 1 & 7 & 4 & 4 \\
P2  & 23 & F & 4 & 3 & 5 & 3 & 5 & 3 & 6 & 2 & 5 \\
P3  & 26 & M & 7 & 4 & 5 & 5 & 3 & 4 & 6 & 2 & 4 \\
P4  & 26 & F & 3 & 4 & 7 & 3 & 5 & 2 & 6 & 2 & 5 \\
P5  & 19 & M & 5 & 4 & 5 & 3 & 3 & 5 & 6 & 3 & 7 \\
P6  & 24 & F & 7 & 4 & 3 & 3 & 5 & 2 & 5 & 1 & 3 \\
P7  & 19 & M & 5 & 3 & 4 & 3 & 2 & 2 & 4 & 2 & 5 \\
P8  & 29 & M & 6 & 5 & 5 & 2 & 5 & 1 & 6 & 1 & 1 \\
P9  & 25 & M & 7 & 5 & 7 & 7 & 4 & 2 & 7 & 2 & 7 \\
P10 & 23 & F & 7 & 6 & 5 & 5 & 5 & 5 & 6 & 3 & 5 \\
P11 & 26 & F & 5 & 6 & 5 & 2 & 6 & 5 & 3 & 1 & 3 \\
P12 & 34 & M & 5 & 5 & 6 & 3 & 5 & 5 & 6 & 2 & 3 \\
P13 & 24 & F & 7 & 7 & 7 & 5 & 6 & 6 & 6 & 3 & 6 \\
P14 & 20 & F & 5 & 5 & 5 & 4 & 5 & 3 & 7 & 4 & 3 \\
P15 & 27 & F & 7 & 5 & 5 & 3 & 7 & 6 & 6 & 1 & 6 \\
P16 & 30 & M & 6 & 5 & 2 & 5 & 4 & 2 & 7 & 1 & 6 \\
P17 & 20 & M & 7 & 5 & 4 & 3 & 3 & 2 & 7 & 2 & 4 \\
P18 & 25 & F & 7 & 5 & 5 & 7 & 5 & 3 & 6 & 1 & 4 \\
P19 & 20 & F & 5 & 4 & 5 & 3 & 5 & 5 & 3 & 2 & 3 \\
P20 & 23 & M & 7 & 5 & 5 & 2 & 2 & 3 & 7 & 1 & 3 \\
\bottomrule
\end{tabular}
\end{table}

\noindent\textbf{Pre-study questionnaire items.}

\begin{itemize}
    \item \textbf{Q1 - Co-viewing Preference}: I like watching baseball games with other people.

    \item \textbf{Q2 - Talkativeness During Co-viewing}: I tend to talk a lot when watching a game with other people.

    \item \textbf{Q3 - Expressiveness While Viewing}: I tend to vocalize or outwardly express my emotions while watching a game.

    \item \textbf{Q4 - High-five/Fist-bump Habit}: When watching a game with other people, I tend to exchange high-fives or fist bumps with the people watching with me.

    \item \textbf{Q5 - Arm/Shoulder Patting Habit}: When watching a game with other people, I tend to lightly pat the arm or shoulder of the person watching with me.

    \item \textbf{Q6 - General Physical-touch Tendency}: I tend to use light physical contact during everyday conversation.

    \item \textbf{Q7 - Baseball Understanding}: I believe that I understand baseball rules and game situations well.

    \item \textbf{Q8 - Robot Interaction Familiarity}: I am familiar with interacting with robots or humanoid robots.

    \item \textbf{Q9 - Robot Touch Acceptance}: I am comfortable with a robot physically touching me.
\end{itemize}

\section{Counterbalancing Details}
\label{app:counterbalancing}

Condition order and stimulus assignment were counterbalanced independently across participants. The Condition Order column shows the sequence in which the four conditions were experienced. Columns C1-C4 show the four clips presented under each condition, listed in their within-condition presentation order.

\begin{table}[!h]
\centering
\caption{Complete participant-level counterbalancing schedule. Condition Order indicates the sequence of the four experimental conditions. Entries under C1-C4 indicate the four stimulus clips assigned to that condition, in presentation order.}
\label{tab:counterbalancing_full}
\Description{Participant-level counterbalancing schedule for 20 participants. Each row lists the order in which a participant experienced conditions C1 through C4 and the four baseball clips assigned to each condition. Condition order and stimulus assignment are rotated across participants so that conditions appear across presentation positions and stimuli are distributed across conditions.}
\resizebox{\textwidth}{!}{
\begin{tabular}{clllll}
\toprule
\textbf{Participant} &
\textbf{Condition Order} &
\textbf{C1} &
\textbf{C2} &
\textbf{C3} &
\textbf{C4} \\
\midrule
P1  & C1 $\rightarrow$ C2 $\rightarrow$ C4 $\rightarrow$ C3
& DP4, K3, H2, HR1
& HR2, H3, K4, DP1
& H4, DP2, HR3, K1
& K2, HR4, DP3, H1 \\

P2  & C2 $\rightarrow$ C3 $\rightarrow$ C1 $\rightarrow$ C4
& K4, HR2, DP1, H3
& DP2, K1, H4, HR3
& HR4, H1, K2, DP3
& H2, DP4, HR1, K3 \\

P3  & C3 $\rightarrow$ C4 $\rightarrow$ C2 $\rightarrow$ C1
& H4, DP2, HR3, K1
& K2, HR4, DP3, H1
& DP4, K3, H2, HR1
& HR2, H3, K4, DP1 \\

P4  & C4 $\rightarrow$ C1 $\rightarrow$ C3 $\rightarrow$ C2
& HR4, H1, K2, DP3
& H2, DP4, HR1, K3
& K4, HR2, DP1, H3
& DP2, K1, H4, HR3 \\

P5  & C1 $\rightarrow$ C2 $\rightarrow$ C4 $\rightarrow$ C3
& HR2, H3, K4, DP1
& H4, DP2, HR3, K1
& K2, HR4, DP3, H1
& DP4, K3, H2, HR1 \\

P6  & C2 $\rightarrow$ C3 $\rightarrow$ C1 $\rightarrow$ C4
& H4, DP2, HR3, K1
& K2, HR4, DP3, H1
& DP4, K3, H2, HR1
& HR2, H3, K4, DP1 \\

P7  & C3 $\rightarrow$ C4 $\rightarrow$ C2 $\rightarrow$ C1
& K2, HR4, DP3, H1
& DP4, K3, H2, HR1
& HR2, H3, K4, DP1
& H4, DP2, HR3, K1 \\

P8  & C4 $\rightarrow$ C1 $\rightarrow$ C3 $\rightarrow$ C2
& DP4, K3, H2, HR1
& HR2, H3, K4, DP1
& H4, DP2, HR3, K1
& K2, HR4, DP3, H1 \\

P9  & C1 $\rightarrow$ C2 $\rightarrow$ C4 $\rightarrow$ C3
& H4, DP2, HR3, K1
& K2, HR4, DP3, H1
& DP4, K3, H2, HR1
& HR2, H3, K4, DP1 \\

P10 & C2 $\rightarrow$ C3 $\rightarrow$ C1 $\rightarrow$ C4
& HR4, H1, K2, DP3
& H2, DP4, HR1, K3
& K4, HR2, DP1, H3
& DP2, K1, H4, HR3 \\

P11 & C3 $\rightarrow$ C4 $\rightarrow$ C2 $\rightarrow$ C1
& DP4, K3, H2, HR1
& HR2, H3, K4, DP1
& H4, DP2, HR3, K1
& K2, HR4, DP3, H1 \\

P12 & C4 $\rightarrow$ C1 $\rightarrow$ C3 $\rightarrow$ C2
& K4, HR2, DP1, H3
& DP2, K1, H4, HR3
& HR4, H1, K2, DP3
& H2, DP4, HR1, K3 \\

P13 & C1 $\rightarrow$ C2 $\rightarrow$ C4 $\rightarrow$ C3
& HR4, H1, K2, DP3
& H2, DP4, HR1, K3
& K4, HR2, DP1, H3
& DP2, K1, H4, HR3 \\

P14 & C2 $\rightarrow$ C3 $\rightarrow$ C1 $\rightarrow$ C4
& DP4, K3, H2, HR1
& HR2, H3, K4, DP1
& H4, DP2, HR3, K1
& K2, HR4, DP3, H1 \\

P15 & C3 $\rightarrow$ C4 $\rightarrow$ C2 $\rightarrow$ C1
& H3, DP1, HR2, K4
& K1, HR3, DP2, H4
& DP3, K2, H1, HR4
& HR1, H2, K3, DP4 \\

P16 & C4 $\rightarrow$ C1 $\rightarrow$ C3 $\rightarrow$ C2
& K1, HR3, DP2, H4
& DP3, K2, H1, HR4
& HR1, H2, K3, DP4
& H3, DP1, HR2, K4 \\

P17 & C1 $\rightarrow$ C2 $\rightarrow$ C4 $\rightarrow$ C3
& K3, HR1, DP4, H2
& DP1, K4, H3, HR2
& HR3, H4, K1, DP2
& H1, DP3, HR4, K2 \\

P18 & C2 $\rightarrow$ C3 $\rightarrow$ C1 $\rightarrow$ C4
& DP1, K4, H3, HR2
& HR3, H4, K1, DP2
& H1, DP3, HR4, K2
& K3, HR1, DP4, H2 \\

P19 & C3 $\rightarrow$ C4 $\rightarrow$ C2 $\rightarrow$ C1
& HR3, H4, K1, DP2
& H1, DP3, HR4, K2
& K3, HR1, DP4, H2
& DP1, K4, H3, HR2 \\

P20 & C4 $\rightarrow$ C1 $\rightarrow$ C3 $\rightarrow$ C2
& H1, DP3, HR4, K2
& K3, HR1, DP4, H2
& DP1, K4, H3, HR2
& HR3, H4, K1, DP2 \\
\bottomrule
\end{tabular}
}
\end{table}

Across participants, condition order and stimulus assignment were rotated so that each condition appeared equally often in each presentation position and each stimulus was distributed across conditions. Within each condition, event-category order was also balanced across trial positions.

\section{Questionnaire Items}
\label{app:questionnaire}

All questionnaire items were rated on a 7-point Likert scale (1 = Strongly disagree, 7 = Strongly agree).

\subsection{Clip-Level Questionnaire}
\label{app:clipquestionnaire}

After each clip, participants responded to five single-item measures capturing their immediate perceptions of the robot's reaction.

\begin{itemize}
    \item \textbf{Momentary Co-Experience}: I felt that I was experiencing the moment of the game together with the robot.

    \item \textbf{Contextual Fit}: The robot's reaction fit the game situation well.

    \item \textbf{Naturalness}: The robot's reaction felt natural.

    \item \textbf{Clarity}: I could easily understand what the robot was trying to express.

    \item \textbf{Perceived Robot Excitement}: I felt that the robot was very excited.
\end{itemize}

\subsection{Condition-Level Questionnaire}
\label{app:conditionquestionnaire}

After experiencing all four clips in each condition, participants completed 15 condition-level questionnaire items. Four items adapted from the IMI Interest/Enjoyment subscale~\cite{ryan1983relation} were combined to measure \textit{Enjoyment}. The remaining items assessed different aspects of the overall co-viewing experience.

\paragraph{Enjoyment}
The following four items were adapted from the IMI Interest/Enjoyment subscale.

\begin{itemize}
    \item I really enjoyed watching the game in this way.

    \item Watching the game in this way was fun.

    \item Watching the game in this way was boring. \textit{(reverse-coded)}

    \item While watching the game in this way, I felt that I was enjoying the experience.
\end{itemize}

\paragraph{Other Co-viewing Experience Measures}

\begin{itemize}
    \item \textbf{Desire for Emotional Sharing}: While watching the game, I wanted to share more emotions with the robot.

    \item \textbf{Emotional Sharing}: I felt that I was sharing the emotions of the game with the robot.

    \item \textbf{Distraction}: The robot's reactions distracted me from watching the game.

    \item \textbf{Comfort}: I felt comfortable while watching the game with the robot.

    \item \textbf{Game Understanding}: I felt that the robot understood the game situation well.

    \item \textbf{Response Pressure}: When the robot reacted, I felt pressure to respond to it as well.

    \item \textbf{Social Partner}: The robot felt like a social partner who was with me, rather than simply a device.

    \item \textbf{Co-Presence}: I felt that the robot and I were aware of each other's presence and participating in the same viewing situation.

    \item \textbf{Robot Aware}: I felt that the robot was aware of my presence.

    \item \textbf{Immersion}: The robot's reactions helped me become more immersed in the game.

    \item \textbf{Robot Focus}: I felt that the robot was paying attention to the video.
\end{itemize}

\section{Robot-Directed Gaze Classification and Validation}
\label{app:gaze-details}

\subsection{Gaze Classification Procedure}

The participant-facing RGB videos were originally recorded at 15 fps and sampled at 5 fps for gaze analysis. We estimated gaze using GazeLLE with the DINOv2 ViT-B/14 backbone and in/out prediction head (\texttt{gazelle\_dinov2\_vitb14\_inout})~\cite{ryan2025gazelle}. For each sampled frame, the participant's face was localized, and the frame was classified as \textsc{robot}, \textsc{not\_robot}, or \textsc{unknown}. Frames in which the face could not be localized were classified as \textsc{unknown} and excluded from subsequent analyses.

A three-frame centered median filter was applied separately to the in-frame score, the horizontal and vertical gaze-location coordinates, and the robot-region score before classification. The robot region was defined as a fixed rectangular region of interest (ROI) spanning normalized image coordinates \(x=[0.60,0.84]\) and \(y=[0.14,0.98]\), with the origin at the upper-left corner of the image. For each frame, the peak gaze location was obtained from the global maximum of the GazeLLE heatmap and converted to normalized image coordinates using the center of the corresponding heatmap cell. The robot-region score was defined as the maximum heatmap value among all cells falling within the robot ROI.

After temporal filtering, a frame was classified as \textsc{robot} when the smoothed in-frame gaze score was at least 0.10 and either (1) the smoothed peak gaze coordinates lay within the robot ROI, that is, \(0.60 \leq x \leq 0.84\) and \(0.14 \leq y \leq 0.98\), or (2) the smoothed robot-region score was at least 0.50. The second criterion allowed a frame to be classified as robot-directed even when the global heatmap peak lay just outside the ROI but the heatmap still contained sufficiently strong activation within the robot region. All other valid frames were classified as \textsc{not\_robot}.

\subsection{Manual Annotation and Inter-Rater Agreement}

To assess the reliability of the gaze labels, two authors independently annotated all 64 clips from P1-P4 at the same 5 fps sampling rate. Each sampled frame was labeled as either \textsc{robot} or \textsc{not\_robot}, yielding 10,243 labeled frames per annotator. The annotators showed high frame-level agreement (Cohen's $\kappa=.93$). At the episode level, the first and second annotators identified 48 and 47 robot-look episodes, respectively. Forty-six episodes identified by each annotator overlapped with an episode identified by the other annotator, with most disagreements occurring around the temporal boundaries of otherwise shared episodes.

\subsection{Held-Out Classifier Validation}

P01 was used to select the gaze-score thresholds and temporal smoothing parameters. After parameter selection, these values were fixed and no further adjustments were made based on P02-P04. We used the 48 clips from P02-P04 as a held-out validation set for the automated classifier.

Table~\ref{tab:gaze-validation} summarizes agreement between the automated classifications and the two human annotators. Against the first annotator, the classifier achieved Cohen's $\kappa=.85$, precision of .91, recall of .81, and an F1 score of .86. Agreement with the second annotator was comparable ($\kappa=.82$, precision = .88, recall = .79, F1 = .83). These results indicate that the automated classifications were not dependent on the labeling decisions of a single annotator.

\begin{table}[h]
\centering
\small
\caption{Held-out validation of the automated robot-directed gaze classifier on P02-P04. Precision, recall, and F1 treat \textsc{robot} as the positive class.}
\Description{A table reporting Cohen's kappa, precision, recall, and F1 score for the automated gaze classifier compared with each of two human annotators on the held-out P02-P04 clips.}
\label{tab:gaze-validation}
\begin{tabular}{lcccc}
\toprule
\textbf{Comparison} & $\boldsymbol{\kappa}$ & \textbf{Precision} & \textbf{Recall} & \textbf{F1} \\
\midrule
Model vs. Annotator 1 & .85 & .91 & .81 & .86 \\
Model vs. Annotator 2 & .82 & .88 & .79 & .83 \\
\bottomrule
\end{tabular}
\end{table}

\subsection{Error Characteristics and Scope of the Measure}

The classifier was more likely to miss manually annotated robot-directed looks than to produce false detections, as reflected in its higher precision than recall. This tendency was more pronounced for C3 than for C4 in the held-out data, suggesting that estimates for C3 should be interpreted conservatively.

Our measure was intentionally defined to capture gaze directed toward the robot's body, rather than general visual attention away from the game. In C3, participants occasionally looked toward the point of contact on their own arm or shoulder rather than toward the robot. Such frames were not considered robot-directed gaze. Accordingly, the reported measure does not capture all interaction-related gaze shifts that may have occurred during physical interaction.

\subsection{Robot-Directed Gaze Around Reaction Onset}
\label{app:gaze-reaction-onset}

\begin{table}[H]
    \centering
    \caption{Detailed results for robot-directed gaze across the whole clip and around reaction onset. Descriptive statistics are reported as $M$ ($SD$) in percentages across 20 participants. Proportions were calculated across four clips per participant and condition, using valid observation time within the corresponding interval as the denominator.}
    \Description{A table comparing robot-directed gaze percentages across four conditions for the whole clip and the three-second windows before and after reaction onset. C1 has no recorded robot-directed gaze in either onset window. C3 and C4 show pronounced increases after reaction onset. C3 has the highest post-onset mean, whereas C4 has the highest whole-clip mean.}
    \label{tab:gaze-reaction-onset}
    \begin{tabular}{lccc}
        \toprule
        Condition
        & Whole clip
        & \shortstack{Before reaction onset\\($-3$ to $0$\,s)}
        & \shortstack{After reaction onset\\($0$ to $3$\,s)}\\
        \midrule
        C1 & 0.72 (1.01) & 0.00 (0.00) & 0.00 (0.00) \\
        C2 & 1.22 (1.51) & 0.58 (1.82) & 2.21 (4.67) \\
        C3 & 7.20 (3.53) & 0.13 (0.41) & 35.83 (18.21) \\
        C4 & 9.21 (4.27) & 0.67 (2.12) & 12.83 (7.20) \\
        \bottomrule
    \end{tabular}
\end{table}

\section{Detailed Questionnaire Results}
\label{app:detailedquestionnaires}

\subsection{Detailed Clip-level Questionnaire Results}
\label{app:detailedcliplevelresults}

\begin{table}[H]
\centering
\caption{Detailed results for the clip-level measures. Descriptive statistics are reported as $M$ ($SD$). Means and standard deviations were computed from each participant's average across the four clips within each condition. Condition and presentation-order effects were evaluated using likelihood-ratio tests from the mixed-effects models described in the main text.}
\Description{Descriptive statistics and mixed-effects model results for five clip-level measures across C1 through C4. Momentary Co-Experience shows a significant condition effect, with means increasing from 4.99 in C1 to 5.54, 5.64, and 5.56 in C2 through C4. Perceived Robot Excitement also shows a significant condition effect, with C2 through C4 rated higher than C1. Contextual Fit, Naturalness, and Clarity show no significant condition effects. Naturalness shows a significant presentation-order effect.}
\label{tab:clip_detailed}
\resizebox{\textwidth}{!}{
\begin{tabular}{lcccccc}
\toprule
\textbf{Measure} &
\textbf{C1} &
\textbf{C2} &
\textbf{C3} &
\textbf{C4} &
\textbf{Condition Effect} &
\textbf{Order Effect} \\
\midrule
\textbf{Momentary Co-Experience}
& 4.99 (1.13)
& 5.54 (0.88)
& 5.64 (0.84)
& 5.56 (0.92)
& $\chi^2(3)=11.35,\ p=.010$
& $\chi^2(3)=3.08,\ p=.380$ \\

Contextual Fit
& 5.45 (0.94)
& 5.95 (0.69)
& 5.40 (1.32)
& 5.51 (1.14)
& $\chi^2(3)=6.39,\ p=.094$
& $\chi^2(3)=4.98,\ p=.173$ \\

Naturalness
& 5.26 (0.85)
& 5.67 (0.83)
& 5.20 (1.41)
& 5.16 (1.18)
& $\chi^2(3)=5.74,\ p=.125$
& $\chi^2(3)=8.59,\ p=.035$ \\

Clarity
& 5.94 (0.88)
& 6.11 (0.75)
& 6.04 (0.74)
& 6.09 (0.68)
& $\chi^2(3)=1.59,\ p=.661$
& $\chi^2(3)=6.15,\ p=.105$ \\

\textbf{Perceived Robot Excitement}
& 4.69 (1.22)
& 5.50 (0.90)
& 5.49 (1.13)
& 5.58 (0.99)
& $\chi^2(3)=25.23,\ p<.001$
& $\chi^2(3)=4.31,\ p=.230$ \\
\bottomrule
\end{tabular}
}
\end{table}

\subsection{Detailed Condition-level Questionnaire Results}
\label{app:condition-detailed}
\begin{table}[H]
\centering
\caption{Detailed results for the condition-level measures. Descriptive statistics are reported as $M$ ($SD$). Condition and presentation-order effects were evaluated using likelihood-ratio tests from the mixed-effects models described in the main text.}
\Description{Descriptive statistics and mixed-effects model results for ten condition-level co-viewing measures across C1 through C4. Significant condition effects are found for Enjoyment, Emotional Sharing, Distraction, Response Pressure, and Social Presence. Enjoyment is higher in the embodied conditions than in C1, Social Presence is highest in C3 and C4, Distraction is highest in C3, and Response Pressure is highest in C4. Significant presentation-order effects are found for Desire for Emotional Sharing, Comfort, Response Pressure, Social Presence, and Immersion.}
\label{tab:condition_detailed}
\resizebox{\textwidth}{!}{
\begin{tabular}{lcccccc}
\toprule
\textbf{Measure} &
\textbf{C1} &
\textbf{C2} &
\textbf{C3} &
\textbf{C4} &
\textbf{Condition Effect} &
\textbf{Order Effect} \\
\midrule
\textbf{Enjoyment}
& 4.49 (1.54)
& 5.31 (1.31)
& 5.26 (1.13)
& 5.61 (0.73)
& $\chi^2(3)=14.16,\ p=.003$
& $\chi^2(3)=4.94,\ p=.176$ \\

Desire for Emotional Sharing
& 5.60 (1.23)
& 5.50 (1.57)
& 5.45 (1.47)
& 5.40 (1.10)
& $\chi^2(3)=1.43,\ p=.699$
& $\chi^2(3)=8.13,\ p=.043$ \\

\textbf{Emotional Sharing}
& 4.05 (1.64)
& 4.75 (1.80)
& 4.85 (1.50)
& 5.15 (1.14)
& $\chi^2(3)=9.80,\ p=.020$
& $\chi^2(3)=2.95,\ p=.399$ \\

\textbf{Distraction}
& 2.15 (0.99)
& 2.00 (1.34)
& 3.05 (1.73)
& 2.60 (1.31)
& $\chi^2(3)=13.02,\ p=.005$
& $\chi^2(3)=7.39,\ p=.060$ \\

Comfort
& 4.60 (1.39)
& 4.80 (1.54)
& 4.25 (1.48)
& 4.75 (1.25)
& $\chi^2(3)=4.97,\ p=.174$
& $\chi^2(3)=12.03,\ p=.007$ \\

Game Understanding
& 5.80 (0.95)
& 6.00 (0.97)
& 6.15 (0.75)
& 5.90 (1.17)
& $\chi^2(3)=6.62,\ p=.085$
& $\chi^2(3)=2.25,\ p=.523$ \\

\textbf{Response Pressure}
& 2.50 (1.61)
& 2.95 (1.79)
& 3.90 (1.89)
& 4.20 (1.74)
& $\chi^2(3)=32.00,\ p<.001$
& $\chi^2(3)=38.60,\ p<.001$ \\

\textbf{Social Presence}
& 3.65 (1.16)
& 3.83 (1.46)
& 4.87 (0.95)
& 5.02 (1.24)
& $\chi^2(3)=37.87,\ p<.001$
& $\chi^2(3)=22.75,\ p<.001$ \\

Immersion
& 4.40 (1.57)
& 4.10 (1.89)
& 4.10 (1.83)
& 4.65 (1.57)
& $\chi^2(3)=3.75,\ p=.290$
& $\chi^2(3)=8.28,\ p=.041$ \\

Robot Focus
& 5.65 (1.04)
& 6.10 (0.91)
& 5.85 (1.23)
& 5.70 (1.38)
& $\chi^2(3)=3.70,\ p=.296$
& $\chi^2(3)=1.61,\ p=.656$ \\
\bottomrule
\end{tabular}
}
\end{table}

\newpage
\subsection{Detailed Novelty-effects Analysis Results}
\label{app:novelty-analysis-results}

\begin{table}[H]
    \centering
    \small
    \setlength{\tabcolsep}{5pt}
    \caption{Detailed results of the novelty-effects analysis for the clip-level measures. Interaction coefficients ($\beta$) are reported with standard errors (SE) and pointwise 95\% confidence intervals. Interaction effects were evaluated using likelihood-ratio tests from the mixed-effects models described in the main text.}
    \label{tab:novelty-clip}
    \Description{A table reporting the embodiment-by-presentation-order interaction for five clip-level measures. Columns show the measure, interaction coefficient, standard error, 95 percent confidence interval, likelihood-ratio chi-square statistic with one degree of freedom, and unadjusted p-value. All five interaction coefficients are positive. Momentary Co-Experience and Perceived Robot Excitement show statistically significant interactions, while Contextual Fit, Naturalness, and Clarity do not.}
    \begin{tabular}{@{}lrrcrr@{}}
        \toprule
        Measure & $\beta$ & SE & 95\% CI & $\chi^2(1)$ & $p$ \\
        \midrule
        Momentary Co-Experience & 0.56 & 0.17 & $[0.23, 0.89]$ & 10.53 & \textbf{.001} \\
        Contextual Fit & 0.35 & 0.21 & $[-0.07, 0.77]$ & 2.62 & .105 \\
        Naturalness & 0.38 & 0.21 & $[-0.02, 0.79]$ & 3.36 & .067 \\
        Clarity & 0.20 & 0.13 & $[-0.06, 0.46]$ & 2.29 & .131 \\
        Perceived Robot Excitement & 0.35 & 0.16 & $[0.04, 0.66]$ & 4.66 & \textbf{.031} \\
        \bottomrule
    \end{tabular}
\end{table}

\begin{table}[H]
    \centering
    \small
    \setlength{\tabcolsep}{5pt}
    \caption{Detailed results of the novelty-effects analysis for the condition-level measures. Interaction coefficients ($\beta$) are reported with standard errors (SE) and pointwise 95\% confidence intervals. Interaction effects were evaluated using likelihood-ratio tests from the mixed-effects models described in the main text.}
    \label{tab:novelty-condition}
    \Description{A table reporting the embodiment-by-presentation-order interaction for ten condition-level measures. Columns show the measure, interaction coefficient, standard error, 95 percent confidence interval, likelihood-ratio chi-square statistic with one degree of freedom, and unadjusted p-value. Enjoyment shows a statistically significant positive interaction. The remaining nine interactions are not statistically significant. Distraction and Response Pressure have negative coefficients, while the other eight measures have positive coefficients.}
    \begin{tabular}{@{}lrrcrr@{}}
        \toprule
        Measure & $\beta$ & SE & 95\% CI & $\chi^2(1)$ & $p$ \\
        \midrule
        Enjoyment & 0.52 & 0.25 & $[0.03, 1.01]$ & 4.23 & \textbf{.040} \\
        Desire for Emotional Sharing & 0.08 & 0.16 & $[-0.23, 0.39]$ & 0.27 & .605 \\
        Emotional Sharing & 0.39 & 0.30 & $[-0.21, 0.98]$ & 1.59 & .207 \\
        Distraction & -0.02 & 0.28 & $[-0.58, 0.53]$ & 0.01 & .933 \\
        Comfort & 0.26 & 0.25 & $[-0.23, 0.75]$ & 1.09 & .296 \\
        Game Understanding & 0.01 & 0.13 & $[-0.23, 0.26]$ & 0.01 & .913 \\
        Response Pressure & -0.31 & 0.29 & $[-0.88, 0.27]$ & 1.07 & .301 \\
        Social Presence & 0.21 & 0.25 & $[-0.27, 0.69]$ & 0.72 & .395 \\
        Immersion & 0.37 & 0.29 & $[-0.21, 0.94]$ & 1.52 & .218 \\
        Robot Focus & 0.03 & 0.22 & $[-0.41, 0.46]$ & 0.01 & .906 \\
        \bottomrule
    \end{tabular}
\end{table}

\subsection{Detailed Presentation-Order effects Analysis Results}
\label{app:detailed-order-effects}
\begin{table}[H]
\centering
\caption{Descriptive statistics for measures showing significant presentation-order effects. Values are reported as $M$ ($SD$).}
\Description{Descriptive statistics across the first through fourth presentation positions for six measures with significant order effects. Response Pressure decreases across positions from a mean of 4.45 in the first block to 2.30 in the fourth, while Social Presence increases from 3.65 to 4.87. Naturalness, Desire for Emotional Sharing, Comfort, and Immersion also have their highest mean ratings in the fourth presentation position.}
\label{tab:order_detailed}
\begin{tabular}{lccccc}
\toprule
\textbf{Measure} &
\textbf{First} &
\textbf{Second} &
\textbf{Third} &
\textbf{Fourth} &
\textbf{Order Effect} \\
\midrule
Naturalness
& 5.08 (1.02)
& 5.22 (1.22)
& 5.25 (1.22)
& 5.75 (0.83)
& $\chi^2(3)=8.59,\ p=.035$ \\

Desire for Emotional Sharing
& 5.35 (1.50)
& 5.40 (1.50)
& 5.40 (1.14)
& 5.80 (1.20)
& $\chi^2(3)=8.13,\ p=.043$ \\

Comfort
& 4.55 (1.19)
& 4.20 (1.64)
& 4.50 (1.47)
& 5.15 (1.23)
& $\chi^2(3)=12.03,\ p=.007$ \\

Response Pressure
& 4.45 (1.76)
& 3.65 (1.81)
& 3.15 (1.87)
& 2.30 (1.38)
& $\chi^2(3)=38.60,\ p<.001$ \\

Social Presence
& 3.65 (1.41)
& 4.40 (1.29)
& 4.45 (1.03)
& 4.87 (1.41)
& $\chi^2(3)=22.75,\ p<.001$ \\

Immersion
& 3.75 (1.77)
& 4.45 (1.64)
& 4.35 (1.53)
& 4.70 (1.84)
& $\chi^2(3)=8.28,\ p=.041$ \\
\bottomrule
\end{tabular}
\end{table}

\end{document}